\documentclass[aps,prl,reprint,amsmath,amssymb,nofootinbib]{revtex4-2}

\usepackage[T1]{fontenc}
\usepackage{lmodern}
\usepackage{bm}
\usepackage{mathtools}
\usepackage{microtype}
\usepackage{xcolor}
\usepackage[colorlinks=true,citecolor=blue!45!black,linkcolor=blue!45!black,urlcolor=blue!45!black]{hyperref}
\usepackage{appendix}
\usepackage{cleveref}
\usepackage{braket}
\usepackage{multirow}
\usepackage{amssymb}
\usepackage{pifont}
\usepackage{float}
\bibpunct{}{}{,}{s}{}{\textsuperscript{,}}

\crefname{equation}{Eq.}{Eqs.}
\crefname{figure}{Fig.}{Figs.}
\crefname{table}{Table}{Tables}
\crefname{section}{Sec.}{Secs.}
\crefname{subsection}{Sec.}{Secs.}
\crefname{appendix}{Appendix}{Appendices}
\crefname{subappendix}{Appendix}{Appendices}
\crefname{subsubappendix}{Appendix}{Appendices}

\newcommand{\kk}{\mathbf{k}}
\newcommand{\qq}{\mathbf{q}}
\newcommand{\kF}{k_{\mathrm F}}
\newcommand{\dd}{\mathrm{d}}
\newcommand{\Om}{\Omega}
\newcommand{\eps}{\varepsilon}
\newcommand{\order}{\mathcal{O}}
\newcommand{\cmark}{\ding{51}}%
\newcommand{\xmark}{\ding{55}}%
\newcommand{\dottedrule}{\noalign{\vskip 0.3ex\hbox to \hsize{\leaders\hbox to 2.5pt{\hss\rule{0.6pt}{0.4pt}\hss}\hfill}\vskip 0.3ex}}
\makeatletter
\let\origsection\section
\renewcommand{\section}{%
  \@startsection{section}{1}{\z@}%
  {1.0\baselineskip}%
  {-0.8em}%
  {\normalfont\itshape}%
}
\makeatother
\begin{document}

\title{Single-particle energy renormalization limits coupled-cluster theory for metals
}

\author{Meng-Fu Chen}
\affiliation{Department of Chemistry and Chemical Biology, Harvard University, Cambridge, MA, USA}

\author{Joonho Lee}
\email{joonholee@g.harvard.edu}
\affiliation{Department of Chemistry and Chemical Biology, Harvard University, Cambridge, MA, USA}

\begin{abstract}
Ring summation and renormalizing single-particle energies are two ways to avoid the infrared divergence of finite-order perturbation theory in metals, both of which are present in coupled-cluster theory with single and double excitations (CCSD). We show that combining renormalized single-particle energies with ring summation in CC theory breaks the long-wavelength limit of the plasmonic response and underestimates the correlation energy in both CCSD and the second-order correction to CCSD, CCSD(2). Adding third-order diagrams to the random-phase approximation improves over CCSD at lower cost by including ring summation but excluding renormalization. These results are shown using the uniform electron gas, \textit{ab initio} metallic systems (lithium and sodium), and an \textit{ab initio} semiconductor, diamond.
\end{abstract}

\maketitle
\section{Introduction.}
With advances in algorithms and computational architectures, wavefunction-based many-body methods are increasingly used to study solids. The wavefunction methods promise systematically improvable accuracy, which modern density functional theory (DFT) still struggles to achieve.\cite{Evarestov_QuantumChemistrySolids2010, Robinson_CondensedPhaseQuantumChemistry2025} 
However, metallic systems pose one of the greatest challenges, with large finite-size effects due to the zero single-particle energy gap in the thermodynamic limit (TDL).
This leads to the divergence of finite-order perturbation theory in the TDL.\cite{GellMann1957} 
One way to avoid this divergence is to perform partial diagrammatic summation up to infinite order, as is done in the direct random-phase approximation (dRPA),\cite{Macke1950,GellMann1957} which is particularly popular in the condensed-matter community. 
Another approach that gained popularity in molecular quantum chemistry is to regularize orbital energies to avoid vanishingly small energy denominators.\cite{lee_regularized_2018, CarterFenk2023}

The most widely used coupled-cluster method, coupled-cluster theory with single and double excitations (CCSD),\cite{Purvis1982, Zhang2019} offers a different viewpoint on the infrared divergence. 
When using Hartree--Fock reference orbitals, CCSD exactly contains infinite-order ring diagrams present in dRPA.\cite{Freeman1977,Scuseria2008}  
However, it is known that CCSD underestimates the correlation energy of the uniform electron gas in the dense regime\cite{Shepherd_RangeSeparatedBruecknerCoupled2014, Neufeld2017, Neufeld2023} and likewise for \textit{ab initio} bulk metals.\cite{Neufeld2022, Neufeld2023} 
With limited numerical evidence\cite{Shepherd_RangeSeparatedBruecknerCoupled2014, SHS_2014_JCP, Masios2023} and no formal analysis, it has been hard to pinpoint which extra diagrams in CCSD lead to the underestimation.
In this Letter, we provide a comprehensive set of numerical results and a formal analysis to identify the origin of the deficiency in CCSD.

{\it Theory.} 
We begin with a model for alkali metals: the 3D uniform electron gas (UEG).
We limit the model to a finite basis and a finite cell, and extrapolate many-body energies to the TDL and basis-set limit. The $N$-electron UEG Hamiltonian is expressed as
\begin{align}
\hat H &= \sum_{\kk\sigma}\frac{k^2}{2}\,a^\dagger_{\kk\sigma}a_{\kk\sigma}
-\frac{N}{2}v_M
\notag\\
&\quad+\frac{1}{2\Omega}\sum_{\substack{\kk_1\sigma_1\\ \kk_2\sigma_2}}\sum_{\qq\neq0}v(q)\,
a^\dagger_{\kk_1+\qq,\sigma_1}a^\dagger_{\kk_2-\qq,\sigma_2}a_{\kk_2\sigma_2}a_{\kk_1\sigma_1},
\label{eq:ueg_H}
\end{align}
where $\Omega$ is the cell volume, $v(q)=4\pi/q^2$ is the Coulomb interaction, the $\qq=0$ term is canceled by the neutralizing positive background, and $v_M$ is the Madelung constant,\cite{schoof2015ab} which accounts for the interaction of each electron with its own periodic images and their background.

For this Hamiltonian, single-excitation amplitudes vanish for spin-restricted reference orbitals, making CCSD equivalent to coupled-cluster with doubles (CCD). The following non-linear equation is the amplitude equation of CCD, 
\begin{align}
(\varepsilon_i &+ \varepsilon_j - \varepsilon_a - \varepsilon_b)t_{ij}^{ab}
= \bar{v}_{ij}^{ab}
\notag\\
\quad 
&+ \sum_{klcd} \left[ \frac{1}{2}\bar{v}_{cd}^{ab}t_{ij}^{cd}
+ \frac{1}{2}\bar{v}_{ij}^{kl}t_{kl}^{ab}
+ \frac{1}{4}\bar{v}_{cd}^{kl}t_{ij}^{cd}t_{kl}^{ab} \right.
\notag\\
&
+ \bar{v}_{cj}^{kb}t_{ik}^{ac}
+ \bar{v}_{ci}^{ka}t_{jk}^{bc}
+ \bar{v}_{cd}^{kl}t_{lj}^{db}t_{ik}^{ac}
\notag\\
&
- \bar{v}_{cj}^{ka}t_{ik}^{bc}
- \bar{v}_{ci}^{kb}t_{jk}^{ac}
- \bar{v}_{cd}^{kl}t_{lj}^{da}t_{ik}^{bc}
\notag\\
&\left. + \frac{1}{2}\bar{v}_{cd}^{kl}
\left(
t_{lj}^{ab}t_{ik}^{cd}
- t_{li}^{ab}t_{jk}^{cd}
+ t_{ij}^{db}t_{kl}^{ac}
- t_{ij}^{da}t_{kl}^{bc}
\right) \right].
\end{align}
Here we use $\bar{v}_{ij}^{ab} = v_{ij}^{ab} - v_{ij}^{ba} = \langle ij||ab\rangle$. The right hand side consists of $\bar{v}_{ij}^{ab}$ (driver), ladder (second row), ring (third row), crossed-ring (fourth row), and mosaic (fifth row) terms, all of which have been closely examined in past works.\cite{Scuseria2013, SHS_2014_JCP, Irmler_DualityRingLadder2019a, Masios2023} In particular, the role of the mosaic term has been identified as renormalizing the single-particle energies (SPEs) by dressing the Fock matrix, resembling a Brueckner effective one-body Hamiltonian.\cite{Scuseria1995, Shepherd_RangeSeparatedBruecknerCoupled2014} 
In fact, if only the driver and mosaic terms are retained, the resulting mosaic CCD (mCCD) exactly corresponds to the recently proposed regularized second-order perturbation theory called BW-s2.\cite{CarterFenk2023, Dittmer2025, Chen_RegularizedPerturbationTheory2025} 
The renormalization introduces an effective shift in band gaps, removing the infrared divergence in metals.\cite{Shepherd_RangeSeparatedBruecknerCoupled2014, SHS_2014_JCP} 

CCSD therefore contains two different mechanisms that each remove infrared divergence in metals. Here, we study the interplay between these two mechanisms, starting with how the renormalized SPEs remove the divergence of finite-order perturbation theory. We then combine this with ring summation and examine the consequences for the response properties of metallic systems. Finally, we show that renormalized SPEs also negatively affect the correlation energy calculated by CCSD, and we suggest a way to remove this effect. 

\section{Analysis of mCCD.} \label{sec:reg}

\begin{figure}[t]
    \centering
    \includegraphics[width=0.95\linewidth]{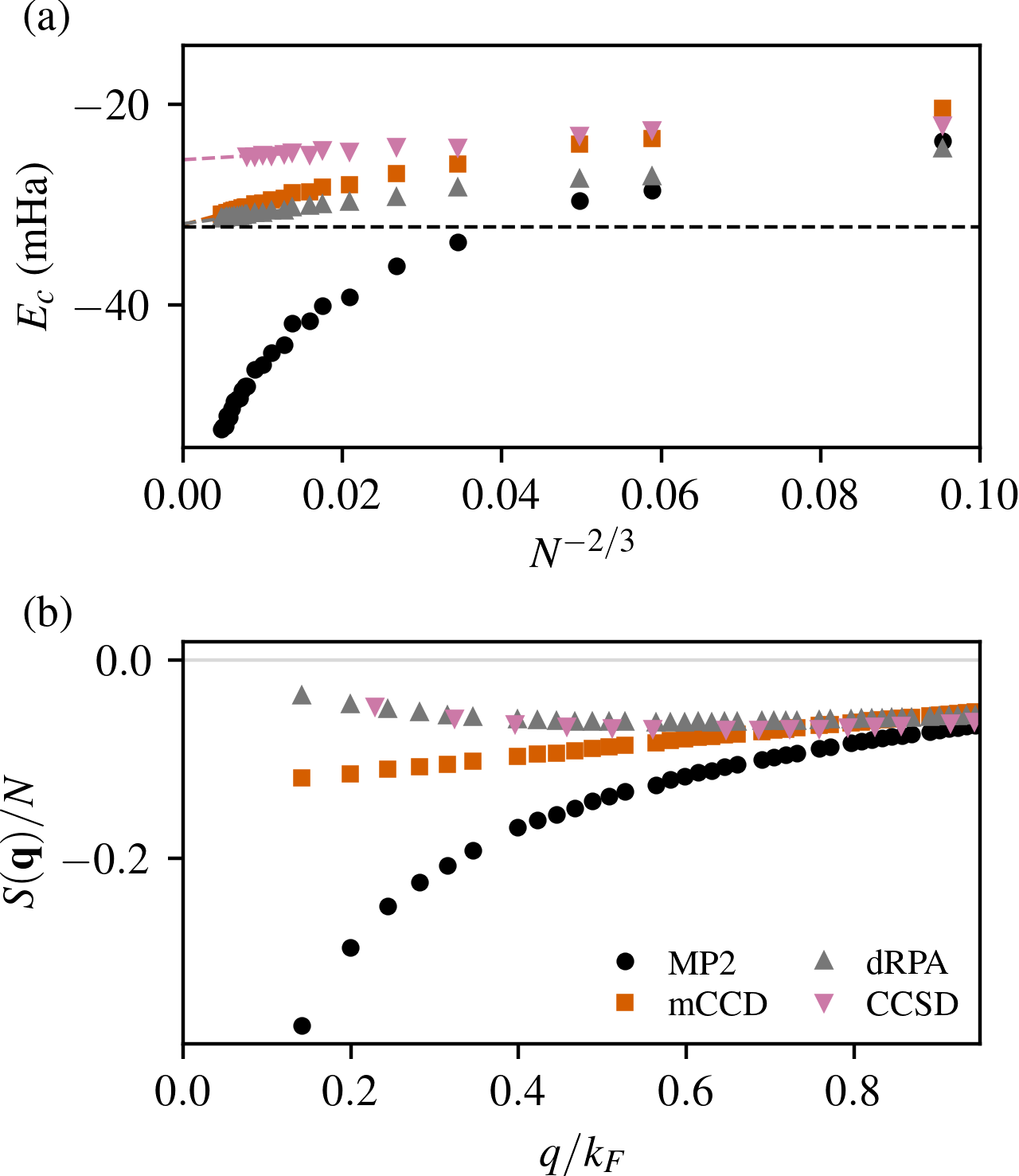}
    \caption{Comparison between mCCD and dRPA for the UEG at $r_s=4$. (a) $E_c$ per electron at the basis-set limit for MP2, mCCD, dRPA, and CCSD. Dashed lines show the $N^{-2/3}$ extrapolation towards the TDL. The horizontal dashed line is the DMC value from Ref.~\citenum{Azadi_CorrelationEnergyParamagnetic2023}. (b) Transition structure factor $S(\qq)/N$ for MP2, mCCD and dRPA at $N=2998$ with CCSD at $N=700$ for comparison. 
    $S(\qq) \to 0$ as $q \to 0$ is the exact long-wavelength behavior.
    }
    \label{fig:1}
\end{figure}

The divergent behavior of second-order M{\o}ller--Plesset perturbation theory (MP2) for 3D metals comes specifically from the direct part of the correlation energy, which has a logarithmic divergence in $N$ when the denominator is taken as the kinetic part of SPE differences, which scales as $\mathcal{O}(q)$.\cite{GellMann1957, SG2013} 
The mCCD amplitude equation naturally renormalizes SPEs,
\begin{align}
(\varepsilon_i &+ \varepsilon_j - \varepsilon_a - \varepsilon_b)t_{ij}^{ab}
= \bar{v}_{ij}^{ab} +\notag \\
&\quad
\frac{1}{2} \sum_{klcd} \left[\bar{v}_{cd}^{kl}
\left(
t_{lj}^{ab}t_{ik}^{cd}
- t_{li}^{ab}t_{jk}^{cd}
+ t_{ij}^{db}t_{kl}^{ac}
- t_{ij}^{da}t_{kl}^{bc}
\right)\right],
\end{align}
which can be solved iteratively. At convergence, the mosaic terms act as a diagonal dressing of the SPEs, and the amplitudes $t(\bar{v},\tilde \varepsilon)$ take a second-order form, 
\begin{align}
t_{ij}^{ab}(\bar v,\tilde \varepsilon) = \frac{\bar v_{ij}^{ab}}{\tilde\varepsilon_i+\tilde\varepsilon_j-\tilde\varepsilon_a-\tilde\varepsilon_b},
\end{align}
with $\tilde\varepsilon_i = \varepsilon_i - \delta\tilde\varepsilon_i$ and $\tilde\varepsilon_a = \varepsilon_a + \delta\tilde\varepsilon_a$, where
\begin{align}
\delta\tilde\varepsilon_i = -\frac12\sum_{kab}\bar v_{ik}^{ab} t_{ik}^{ab}(\bar v,\tilde \varepsilon),\:
\delta\tilde\varepsilon_a = -\frac12\sum_{ijc}\bar v_{ij}^{ac}
t_{ij}^{ac}(\bar v,\tilde \varepsilon).
\label{eq:mccd_shift}
\end{align}
We will use $\varepsilon$ throughout this work to denote HF SPEs, and $\tilde\varepsilon$ for the renormalized SPEs.
In Sec.~\ref{app:IR_PT2} of the Supplementary Material (SM), we show that $\delta\tilde\varepsilon$ has a density-dependent lower bound in the TDL, eliminating the $\mathcal O(q^{-1})$-behavior of the energy denominator in MP2, making the correlation energy strictly convergent in the TDL. This is also shown numerically in \cref{fig:1}(a). 
At $r_s = 4$, mCCD gives a correlation energy per electron of $-32.00$ mHa, close to the fixed-node diffusion Monte Carlo (DMC) value of $-32.23$ mHa\cite{Azadi_CorrelationEnergyParamagnetic2023} and also the dRPA value of $-31.90$ mHa. However, mCCD significantly overestimates $E_c$ at higher densities, much worse than dRPA, as shown in \cref{fig:app_ec_rs1}. 

Although it addresses the infrared divergence successfully, renormalizing the SPEs 
exhibits fundamental deficiencies, especially in the long-wavelength behavior of the correlation energy. We write the correlation energy as
\begin{equation}
E_c = \frac{1}{\Omega}\sum_{\mathbf q}v(\mathbf q)\,S(\mathbf q),
\end{equation}
where $S(\mathbf q)$ is the transition structure factor.\cite{Liao_CommunicationFiniteSize2016a,Gruber_ApplyingCoupledClusterAnsatz2018, Irmler_DualityRingLadder2019a, Masios2023}
The exact long-wavelength behavior of $S(\mathbf q)$ is $\mathcal O(q)$ for $q\to0$ at leading order (see Sec.~\ref{app:sf} of the SM), and this vanishing behavior is the correlation hole sum rule.\cite{Langreth_ExchangecorrelationEnergyMetallic1977a} In \cref{fig:1}(b), we show a numerical investigation of $S(\mathbf q)$ for MP2 and mCCD compared to methods with ring summation (CCSD and dRPA).
For mCCD, $S(\mathbf q)$ stays bounded due to the shift in SPEs, but does not approach zero as $q\to0$, indicative of the lack of screening. Although renormalizing the SPEs cures the divergent behavior of finite-order perturbation theory, ring summation is necessary to recover the correct small-$q$ limit of $E_c$ and $S(\mathbf q)$.

\section{Examining the combined screening of ring and mosaic diagrams.} \label{sec:repart}

As explained above, both ring and mosaic diagrams remove the infrared divergence of finite-order perturbation theory. 
However, it is unclear how these two mechanisms interact when combined, as in CCSD.
To isolate this interplay, we consider a minimal example that combines the two mechanisms: the dRPA correlation energy evaluated on renormalized SPEs, which we denote mosaic dRPA (mdRPA).
The shifts are built from the direct integrals and the direct ring coupled-cluster doubles (drCCD) amplitudes $t(v,\tilde \varepsilon)$,
\begin{align}
\delta\tilde\varepsilon_i = -\sum_{kab}v_{ik}^{ab}t_{ik}^{ab}(v,\tilde \varepsilon),\:
\delta\tilde\varepsilon_a = -\sum_{ijc}v_{ij}^{ac}t_{ij}^{ac}(v,\tilde \varepsilon),
\label{eq:rndrpa_shift}
\end{align}
in contrast to the antisymmetrized quantities in \cref{eq:mccd_shift}.
We re-solve the drCCD amplitude equation with the shifted SPEs until self-consistency, and evaluate the correlation energy from the converged amplitudes using the usual dRPA expression.
mdRPA+SOSEX is defined analogously, with $t$ in \cref{eq:rndrpa_shift} replaced by its antisymmetrized form. Mosaic RPA (mRPA) is similarly defined but with SPE updates using the form of \cref{eq:mccd_shift}, with $t$ obtained by solving the ring-CCD equation.
This is similar in spirit to the Brueckner-RPA method proposed in Ref.~\citenum{Moussa2014}.

\begin{figure}[t]
    \centering
    \includegraphics[width=0.95\linewidth]{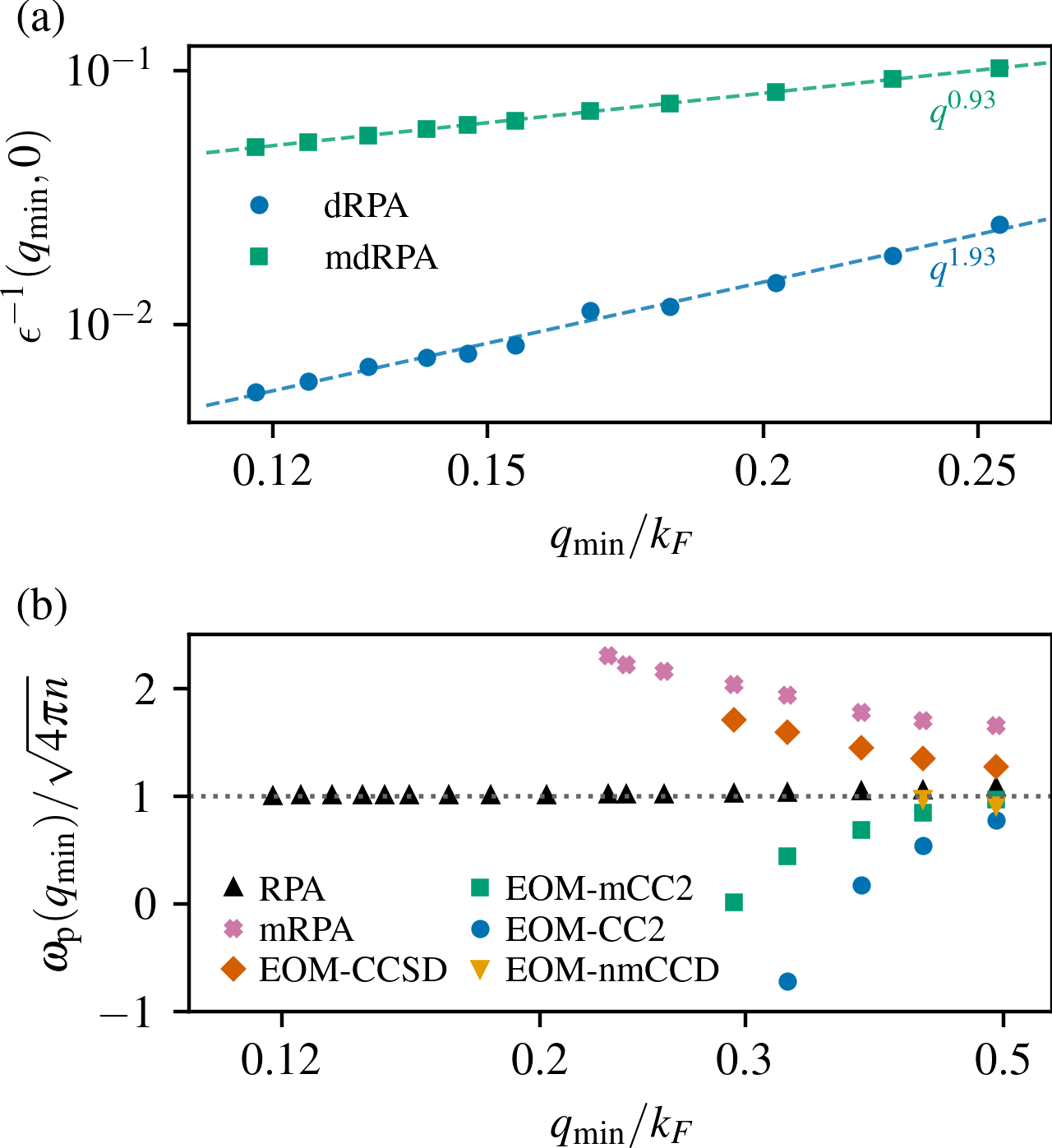}
    \caption{Response properties for UEG at $r_s=4$. 
    (a) Inverse static dielectric function at the smallest momentum transfer $q_{\min}$ of each cell ($N=502$--$5120$), for dRPA with and without SPE renormalization. Here only the kinetic part of the SPEs is used. Dashed lines show power-law fits with the exponents indicated. (b) Plasmon frequency at $q_{\min}$  from variants of EOM-CC explained in the text. The dotted line shows the exact long-wavelength plasmon frequency $\omega_p=\sqrt{4\pi n}$.
    }
    \label{fig:2}
\end{figure}

Similar to mCCD, the particle-hole gap from the renormalized SPEs in mdRPA remains finite in the TDL, as shown in \cref{fig:app_gap}. This gap changes the response properties. The density-density response from the renormalized SPEs is
\begin{equation}
\chi(\qq,\omega)=\frac{4}{\Om}\sum_{\kk}n_\kk(1-n_{\kk+\qq})\,
\frac{\tilde\eps_{\kk+\qq}-\tilde\eps_{\kk}}{\omega^2-(\tilde\eps_{\kk+\qq}-\tilde\eps_{\kk})^2},
\label{eq:dressLind}
\end{equation}
which retains the original Fermi sea occupancy in the numerator but introduces a finite band gap in the denominator. The dielectric function follows as $\epsilon(\qq,\omega) = 1-v(q)\,\chi(\qq,\omega)$.
\cref{fig:2}(a) shows that mdRPA still gives perfect screening ($\epsilon^{-1} \to 0$ as $q\to0$), but $\epsilon^{-1}$ vanishes as $\mathcal{O}(q)$ at small $q$ instead of $\mathcal{O}(q^2)$. For dynamical response, dRPA with gapless SPEs gives rise to a collective mode at the plasmon frequency, where $\epsilon(\qq,\omega_p)=0$.\cite{Giuliani_Vignale_2005}
In the long-wavelength limit, dRPA gives the classical plasmon frequency $\omega_p = \sqrt{4\pi n}$. For mdRPA, however, the finite gap $g$ modifies the long-wavelength dispersion to (see Sec.~\ref{app:response} of the SM for derivation)
\begin{equation}
\omega_p^2 = 4\pi n\left(1 + \frac{3g}{2qk_F}\right),
\end{equation}
which diverges as $q\to0$, as shown in \cref{fig:app_response}.

To understand how these effects translate into coupled-cluster theory, we use the equation-of-motion (EOM) formalism\cite{Stanton1993} to calculate the dynamical structure factor $s(q,\omega)$ of the UEG, where the plasmonic state shows up as the brightest peak (see Sec.~\ref{app:eom_mosaic} of the SM for more details). It has previously been shown that EOM-CCSD, which includes both single and double excitations in the excited-state wavefunction, yields a plasmon peak with significant double excitation behavior and a correlation-induced linewidth, as opposed to a single excitation state within the RPA picture.\cite{PhysRevLett.122.226402} 
In \cref{fig:2}(b) we show the plasmon frequency predicted by different flavors of EOM-CC theory, compared to RPA, which is exact in the long-wavelength limit. mRPA, which uses the renormalized SPEs instead, diverges towards the TDL. 
EOM methods that use second-order perturbation theory amplitudes with either HF SPEs (EOM-CC2) or renormalized SPEs (EOM-mCC2) produce unphysical negative plasmon frequencies towards the TDL due to the lack of screening. 
EOM-CCSD produces plasmon frequencies consistently higher than RPA, in contrast to the known exact behavior,\cite{Giuliani_Vignale_2005} and diverges toward the TDL instead of approaching the classical limit. 
This overestimation comes from the mosaic term in the ground state amplitude equation and the similarity-transformed Hamiltonian, as shown by EOM with no-mosaic CCD (EOM-nmCCD) recovering the RPA plasmon frequency, and is further discussed in Sec.~\ref{app:eom_mosaic} of the SM. 
This echoes previously reported results on the role of Fock-matrix dressing in the excitation energies of small molecules.\cite{Berkelbach2018,Rishi2020} Physically, the renormalized SPEs open a finite gap for every electron-hole pair excitation across the Fermi surface, which stiffens the response of the electron gas and drives up the plasmon frequency. This incorrect description of dynamical response would manifest in surface energies of metallic interfaces, which we discuss in Sec.~\ref{app:2d} of the SM.

\section{Single-particle energy renormalization reduces correlation energy from coupled-cluster theory.}
\begin{figure}[t]
    \centering
    \includegraphics[width=1.0\linewidth]{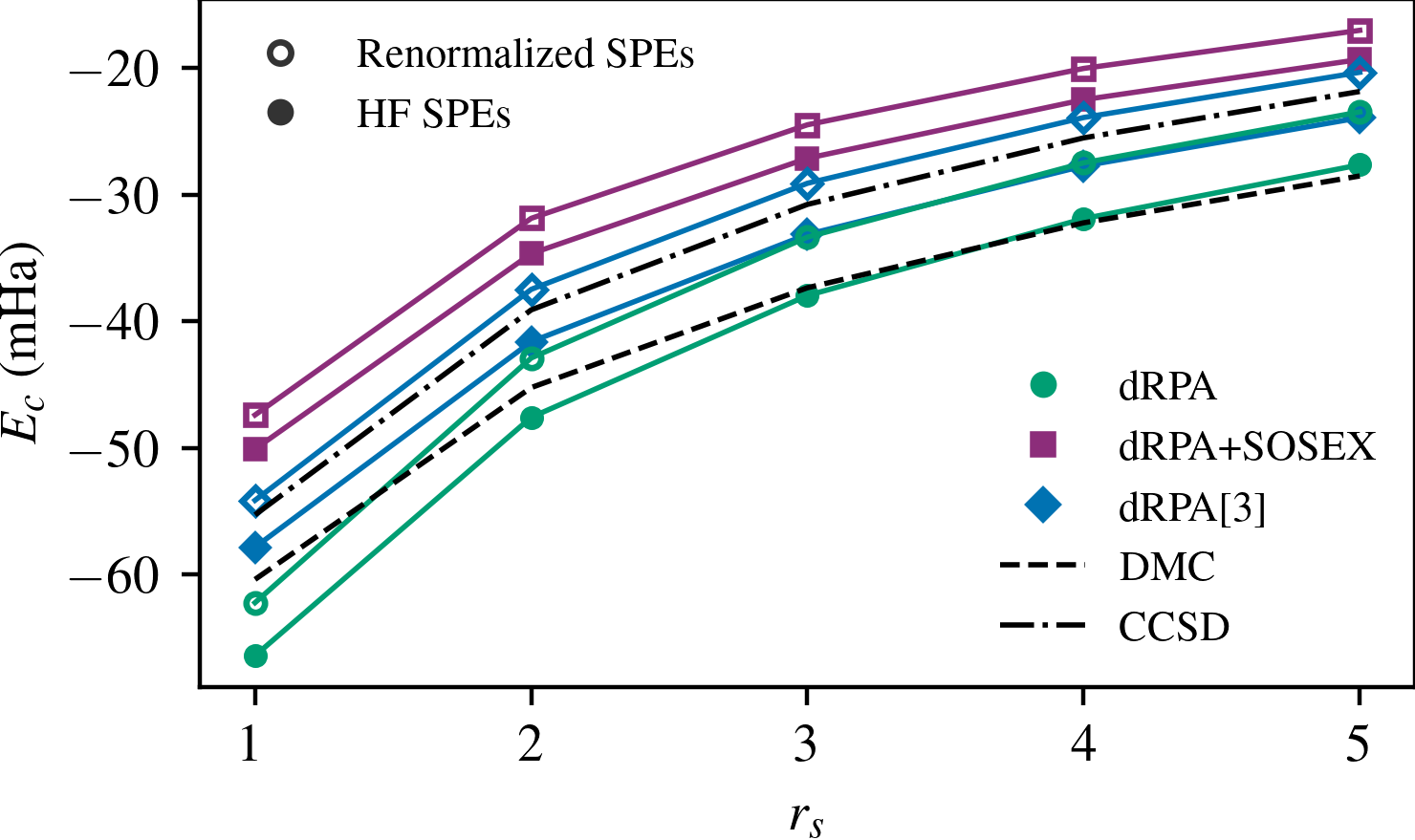}
    \caption{$E_c$ per electron in the CBS/TDL at $r_s=1$--$5$ from dRPA, dRPA+SOSEX, and dRPA[3], compared against CCSD and DMC results from Ref.~\citenum{Azadi_CorrelationEnergyParamagnetic2023}. Filled markers show results with HF SPEs while open markers show results with renormalized SPEs.
    }
    \label{fig:3}
\end{figure}

Another important effect of the renormalized SPEs is a reduction of $E_c$, as shown in \cref{fig:3}. Both dRPA and dRPA+SOSEX correlation energies are reduced when evaluated on renormalized SPEs, at all metallic densities studied. This parallels the effect of the mosaic term on the ladder and ring channels of CCSD shown in Ref.~\citenum{SHS_2014_JCP}. 
Since CCSD is well known to underestimate $E_c$ for metals,\cite{SHS_2014_JCP, Shepherd_RangeSeparatedBruecknerCoupled2014, Neufeld2017, Neufeld2023} removing the mosaic term seems like a natural way to improve CCSD at no additional cost. However, as Scuseria and coworkers also noted,\cite{Scuseria2013, SHS_2014_JCP} the doubles amplitude equations of CCSD do not converge reliably without the mosaic term, so no-mosaic CCD (nmCCD) is not generally applicable (see Sec.~\ref{app:nmccd} of the SM). This motivates an alternative way to reduce the influence of the mosaic term while preserving the desired physical properties.

Unlike full CCSD, the drCCD amplitude equation is stable even without any mosaic terms owing to the structure of the Riccati equation of drCCD.\cite{Scuseria2008}
Therefore, we solve the drCCD amplitude equations and add all third-order diagrammatic contributions contained in CCSD,\cite{RevModPhys.79.291} evaluated with the antisymmetrized drCCD amplitudes. These are the particle-particle, hole-hole, and particle-hole terms.
Adding these contributions to dRPA+SOSEX defines dRPA[3].\cite{Hesselmann2011, Cieliski2023, Syty2025} To include renormalization, we use the mdRPA amplitudes. \cref{fig:3} shows that $E_c/N$ from dRPA[3] with renormalized SPEs lies within 1.7 mHa of CCSD for the UEG across the metallic density range, indicating that dRPA[3] captures almost all important diagrammatic contributions to $E_c/N$ in CCSD. Using HF SPEs instead lowers $E_c/N$ by about 4 mHa at all $r_s$, bringing it closer to DMC. dRPA[3] is also cheaper than CCSD: it requires an iterative $\mathcal{O}(N^4)$ solution of the drCCD amplitude equations\cite{Scuseria2008} plus a one-shot $\mathcal{O}(N^6)$ evaluation of the third-order terms, compared with the iterative $\mathcal{O}(N^6)$ cost of CCSD.

Correlation energies beyond CCSD are needed to achieve high accuracy for metals. However, the gold-standard CCSD(T) diverges for metals for the same reason as finite-order perturbation theory.\cite{SG2013} This has motivated non-divergent triples corrections at the same $\order(N^7)$ cost, most notably CCSD(cT), which includes higher-order terms that screen the triples correction.\cite{Masios2023, Neufeld2023} Here we ask whether SPE renormalization also affects such corrections. To test this effect, we use CCSD(2), a second-order correction to CCSD at the triples and quadruples levels that is comparable in accuracy to CCSD(T) for molecular benchmarks,\cite{Gwaltney2000,Gwaltney2000JCP,Gwaltney2001} because its SPE renormalization enters only through the denominator and can be turned off. Its triples part is
\begin{equation}
E^{\mathrm{CCSD(2)}}_\mathrm{T}=\sum_{\substack{i<j<k\\ a<b<c}}\frac{\langle\mathbf{0}|(1+\Lambda)\bar H|\Phi_{ijk}^{abc}\rangle\,\langle\Phi_{ijk}^{abc}|\bar H|\mathbf{0}\rangle}{\tilde\eps_i+\tilde\eps_j+\tilde\eps_k-\tilde\eps_a-\tilde\eps_b-\tilde\eps_c}.
\label{eq:ccsd2}
\end{equation}
\begin{table}[t]
\caption{$E_c$ per electron (mHa) in the CBS/TDL at $r_s=1$--$5$ from CC methods that include partial triples corrections, compared to CCSD and DMC results from Ref.~\citenum{Azadi_CorrelationEnergyParamagnetic2023}. Details on the finite-size and basis extrapolations are given in Sec.~\ref{app:det_ueg} of the SM.}
\label{tab:ecc}
\begin{ruledtabular}
\begin{tabular}{lccccc}
Method & $r_s=1$ & $r_s=2$ & $r_s=3$ & $r_s=4$ & $r_s=5$\\
\hline
CCSD       & $-55.29$ & $-39.11$ & $-30.78$ & $-25.52$ & $-21.86$\\
CCSD(cT)   & $-60.06$ & $-45.30$ & $-37.38$ & $-32.15$ & $-28.35$\\
CCSD(2)$_\mathrm{T}$    & $-59.67$ & $-44.20$ & $-35.80$ & $-30.28$ & $-26.32$\\
CCSDnm(2)$_\mathrm{T}$ & $-60.14$ & $-45.16$ & $-37.03$ & $-31.64$ & $-27.74$\\
CCSD(2)    & $-60.56$ & $-45.25$ & $-36.82$ & $-31.24$ & $-27.21$\\
CCSDnm(2) & $-61.23$ & $-46.62$ & $-38.55$ & $-33.14$ & $-29.17$\\
DMC        & $-60.39$ & $-45.24$ & $-37.36$ & $-32.23$ & $-28.53$\\
\end{tabular}
\end{ruledtabular}
\end{table}
The denominator uses the one-body part of the CCSD similarity-transformed Hamiltonian, which includes the SPE renormalization from the mosaic terms. Using HF SPEs instead defines CCSDnm(2), which is identical to the CC(2)PT(2) and CCSD(TQ-2) methods in literature\cite{Hirata2001, Eriksen2014} apart from a factorization approximation that reduces the cost of the quadruples term (see Sec.~\ref{app:IR_cc} of the SM for details).
The subscript T denotes variants that include only the triples correction.\cite{Hirata2004} CCSD(cT) has a similar triples correction but includes neither the left-hand $\Lambda$ amplitudes nor SPE renormalization, and thus serves as a reference for a renormalization-free triples correction. In \cref{tab:ecc}, these partial triples corrections largely close the gap between CCSD and DMC, but SPE renormalization in CCSD(2) reduces both the triples and quadruples contributions compared with CCSDnm(2). The triples correction from CCSDnm(2) is slightly larger than that of CCSD(cT) at $r_s=1$ but smaller at lower densities, and the quadruples contribute 0.9--1.5 mHa. Further comparisons with CCSDT and CCSDTQ at small $N$ are given in Sec.~\ref{app:CC_ueg} of the SM. Thus, the SPE renormalization from the mosaic terms of CCSD also reduces the correlation energy of approximate higher-order CC methods built on it. 
CCSDnm(2) lies around 1 mHa below DMC for all $r_s$ studied, and judging from finite-system benchmarks (\cref{tab:app_ecc_N14}), CCSDnm(2) could be outperforming DMC at these densities. We leave a more detailed study for future work.

\section{Ab initio systems.} 
\begin{figure}[t]
    \centering
    \includegraphics[width=0.95\linewidth]{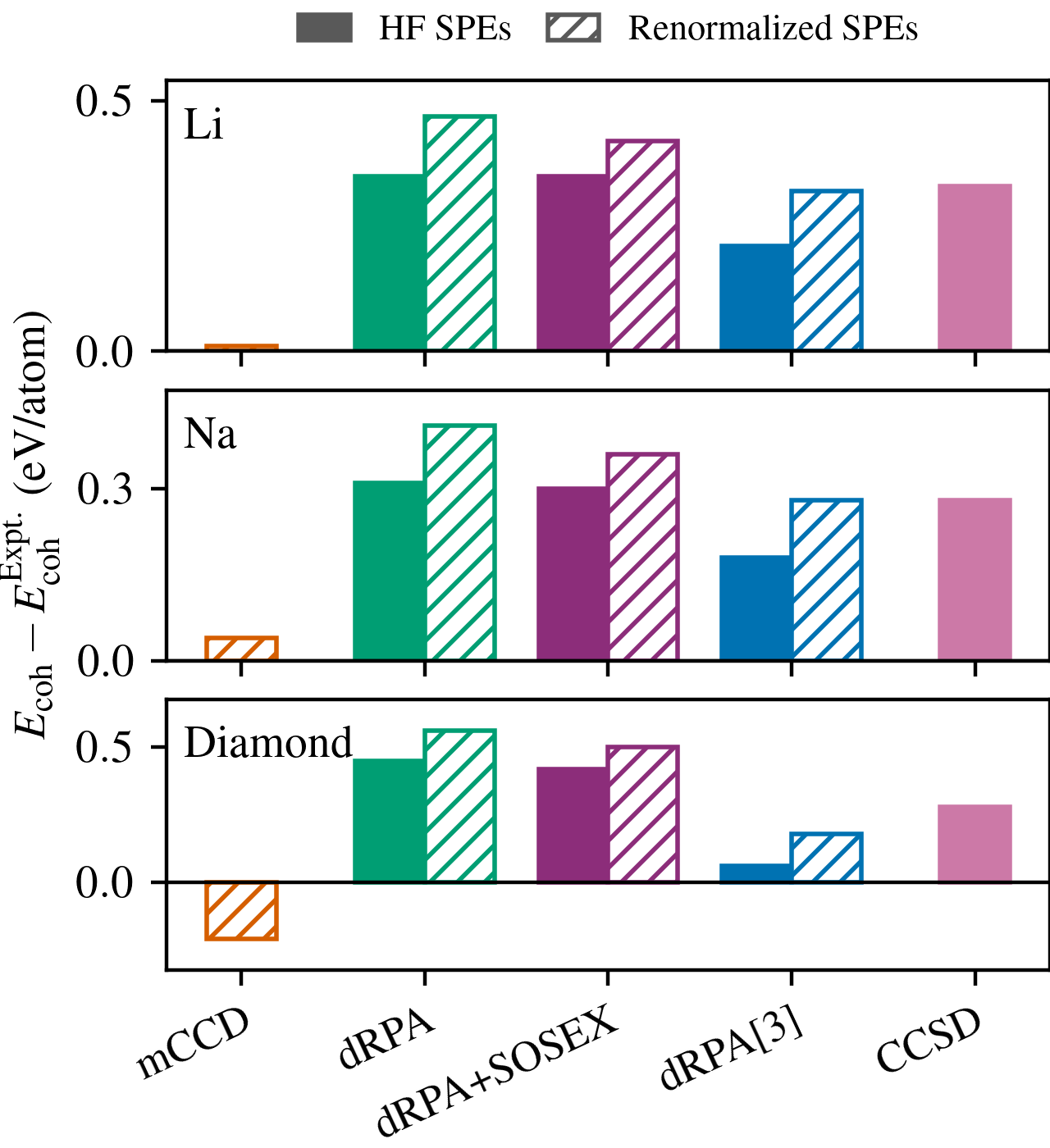}
    \caption{Deviation of cohesive energy $E_\mathrm{coh}$ (eV/atom) of lithium, sodium, and diamond calculated from different methods, with experimental result including zero-point energy (ZPE) correction from Ref.~\citenum{Schimka2011}. Computational details are given in Sec.~\ref{app:abinitio} of the SM.
    Using HF SPEs consistently improves the cohesive energies of the dRPA-based methods considered here.
    }
    \label{fig:ecoh}
\end{figure}

To understand how our conclusions hold for \textit{ab initio} simulations, we evaluate the performance of dRPA[3] on two alkali metals, lithium and sodium, and on diamond. \cref{fig:ecoh} shows the equilibrium cohesive energies from the methods discussed above, compared with CCSD and experiment.\cite{Schimka2011} mCCD reproduces experiment well, while dRPA and dRPA+SOSEX both significantly underestimate the cohesive energy, as previously reported.\cite{Chen_RegularizedPerturbationTheory2025} Renormalized SPEs reduce the accuracy of all dRPA-based methods. Remarkably, dRPA[3] with renormalized SPEs agrees with CCSD to within 0.01 eV/atom for Li and Na. Removing the renormalization brings dRPA[3] 0.1--0.2 eV/atom closer to experiment than CCSD. The same trends hold for diamond, a prototypical semiconductor, suggesting that our observation of mosaic diagrams could extend beyond metallic systems. In Sec.~\ref{app:w411} of the SM, we further show that similar effects appear in molecular thermochemistry benchmarks.

\section{Conclusions.}
In this work, we investigated the interplay and role of two mechanisms (ring and mosaic) by which coupled-cluster theory avoids the infrared divergence of perturbation theory in metals. The gap opening due to mosaic by itself makes second-order perturbation theory finite, but it does not screen the interaction, so the transition structure factor, $S(\mathbf q)$, has the wrong long-wavelength limit. When combined with ring diagrams, the gap now drives the plasmon frequency to diverge as $q\to0$. Because CCSD contains both mechanisms, it inherits this problem: EOM-CCSD overestimates the plasmon frequency, and the same gap causes CCSD to underestimate $E_c$. We showed that the same underestimation carries over to triples corrections built on CCSD. Once the ring diagrams are included, SPE renormalization is no longer needed for convergence, and it generally makes the results worse. Because dropping the mosaic terms makes CCSD numerically unstable, we proposed dRPA[3] with HF SPEs instead. It is cheaper than CCSD and more accurate for the UEG, lithium, and sodium, and we find similar trends for diamond and for molecules. We expect these results to guide the design of CC methods for solids, for both ground and excited states.

\section{Acknowledgments.} This work was supported by the Air Force Office of Scientific Research Young Investigator Program under Award No. FA9550-26-1-B079. 
We thank Martin Head-Gordon and Garnet Chan for discussions at the Marcus Center Workshop on Electronic Structure Theory, June 16-18, 2026, which brought this problem to our attention.
This work used computational resources from the FASRC cluster supported by the FAS Division of Science Research Computing Group at Harvard, the Anvil system at Purdue University, and the TAMU ACES system at Texas A\&M University through allocation CHE260049 from the Advanced Cyberinfrastructure Coordination Ecosystem: Services \& Support (ACCESS) program, supported by National Science Foundation grants \#2138259, \#2138286, \#2138307, \#2137603, and \#2138296.

\section{AI statement.}
The authors used Anthropic's Claude Opus 4.8, Opus 5.5, Fable 5.1, and Fable 5.2 models to assist in code generation and manuscript preparation for this work. Gemini 4 was also used for critical review of the manuscript. All uses were supervised, and the authors verified the outputs. The authors take full responsibility for the content of the manuscript.

\section{Data availability statement.}
The data that support the findings of this article are openly available at \url{https://github.com/Nemo0921/SPE_renorm_limits_CC_data}.

\newpage
\clearpage
\bibliography{reference_clean}

\newpage
\clearpage

\onecolumngrid
\raggedbottom
\begin{center}
\textbf{\large Supplemental Material for ``Single-particle energy renormalization limits coupled-cluster theory for metals''}
\end{center}
\setcounter{section}{0}\setcounter{equation}{0}
\renewcommand{\thesection}{S\arabic{section}}
\renewcommand{\theequation}{S\arabic{equation}}
\renewcommand{\theHsection}{S\arabic{section}}  
\renewcommand{\theHequation}{S\arabic{equation}}
\setcounter{figure}{0}\setcounter{table}{0}
\renewcommand{\thefigure}{S\arabic{figure}}
\renewcommand{\thetable}{S\arabic{table}}
\renewcommand{\theHfigure}{S\arabic{figure}} 
\renewcommand{\theHtable}{S\arabic{table}}
\makeatletter
\let\section\origsection                         
\renewcommand{\thesubsection}{\thesection.\arabic{subsection}}  
\renewcommand{\thesubsubsection}{\thesubsection.\arabic{subsubsection}} 
\renewcommand{\p@subsection}{}            
\renewcommand{\p@subsubsection}{}
\makeatother
\setcounter{secnumdepth}{3}

\section{Exact long wavelength behavior of the 3D uniform electron gas}
\label{app:sf}

The HF SPEs of the 3D uniform electron gas (UEG) are:
\begin{equation} \label{eq:eps_hf}
\eps_k=\tfrac12k^2-\frac{\kF}{\pi}\Bigl(1+\frac{1-x^2}{2x}\ln\Bigl|\frac{1+x}{1-x}\Bigr|\Bigr)-v_M\,\theta(\kF-k) \qquad (x=k/\kF)    
\end{equation}
where the first term is the kinetic contribution and the second term is the exchange self energy. Orbital energies under the Fermi level are corrected by $v_M$ to compensate for the $\qq = 0$ contribution. Effects of electron correlation can be understood by comparing the non-interacting limit of the UEG and the interacting UEG. The two limits can be represented generally by $\hat H_\lambda=\hat T+\lambda\hat V$, where the electron--electron interaction is scaled by a coupling constant $\lambda$.
$\lambda = 0$ is the non-interacting limit and $\lambda = 1$ is the interacting gas.\cite{Nozieres1958NC, Pines_TheoryQuantumLiquids1996} 

The density-density response function $\chi$ for the non-interacting electron gas is the Lindhard function:
\[
\chi_0(\qq,\omega)=\frac{4}{\Omega}\sum_{\kk}n_\kk(1-n_{\kk+\qq})\,
\frac{\eps_{\kk+\qq}-\eps_{\kk}}{\omega^2-(\eps_{\kk+\qq}-\eps_{\kk})^2}
\]
which, in the static limit, is:
\[
\chi_0(\qq,0)=-\frac{4}{\Omega}\sum_{\kk}\frac{n_\kk(1-n_{\kk+\qq})}{\eps_{\kk+\qq}-\eps_{\kk}}.
\]
In the long wavelength limit, $\chi_0(q\to 0,0) = -k_{F}/\pi^2$ is the density of states at the Fermi level. $\chi(\qq,iu)$ is also linked to the static structure factor $s(q)$ by the fluctuation dissipation theorem,
\begin{equation}
s_\lambda(q)=-\frac{1}{\pi n}\int_0^\infty\dd u\,\chi_\lambda(q,iu),
\label{eq:app_fdt}
\end{equation}
giving $s_{\mathrm{HF}}(q) = 3q/4k_{\mathrm{F}} + \mathcal{O}(q^3) + \cdots$.

For the interacting electron gas, perturbation from an external electric field causes density fluctuations that create an induced field that screens the external potential. In the static limit, this is perfect screening of the external charge, which leads to the dielectric constant defined by $\epsilon^{-1}(q,\omega)=1+v(q)\chi(q,\omega)$ behaving as 
$\lim_{q\to0}\epsilon^{-1}(q,0)=0$ in the long wavelength limit. At finite frequencies, perfect screening leads to a single collective mode of electrons, plasmons, that oscillate at the frequency $\omega_p=\sqrt{4\pi n}$. The static structure factor of the interacting gas can also be obtained as $s_{\mathrm{int}}(q) = q^2/2\omega_p + \mathcal{O}(q^4)+\cdots$.\cite{Pines_TheoryQuantumLiquids1996, Langreth_ExchangecorrelationEnergyMetallic1977a} 

The exact form of the correlation energy can be obtained through adiabatic connection:
\begin{align}
    E_c &= \int_0^1\dd\lambda\,[\langle\hat V\rangle_\lambda-\langle\hat V\rangle_0]\\
    &= \frac {N}{2\Omega} \sum_{q} v(q) \int_0^1\dd\lambda\,[s_\lambda(q)-s_{\mathrm{HF}}(q)] \label{eq:ec_sq}
\end{align}
For every $\lambda>0$ the long-wavelength density fluctuations of the interacting gas are plasmons,
and $s_\lambda(q)=q^2/2\omega_p(\lambda)$ with
$\omega_p(\lambda)^2=4\pi n\lambda$.\cite{Pines_TheoryQuantumLiquids1996,
Langreth_ExchangecorrelationEnergyMetallic1977a} Defining the transition structure factor $S(q)$ as $S(q) = \frac{N}{2} \int_0^1\dd\lambda\,[s_\lambda(q)-s_{\mathrm{HF}}(q)]$ such that $E_c = \tfrac{1}{\Omega}\sum_q v(q)S(q)$, we then have:
\begin{equation}
\frac{S(q)}{N}=-\frac12 s_{\mathrm{HF}}(q)+\frac12\int_0^1\dd\lambda\,\frac{q^2}{2\sqrt{\lambda}\,\omega_p}+\dots
=-\frac{3q}{8\kF}+\frac{q^2}{2\omega_p}+\dots
\label{eq:app_slimit}
\end{equation}
In the $q\to0$ limit, the leading order of $S(q)$ thus scales as $\mathcal{O}(q)$, which combined with $v(q)\sim\mathcal{O}(q^{-2})$ gives a finite $E_c$. 

\newpage
\section{Infrared behavior of correlation energy methods}
\label{app:IR_PT2}
\subsection{Comparison between dRPA and second-order perturbation theory}

In the RPA, the response at coupling $\lambda$ is the geometric series
\begin{equation}
\chi_\lambda^{\mathrm {RPA}}=\chi_0+\chi_0\,\lambda v\,\chi_0+\chi_0\,\lambda v\,\chi_0\,\lambda v\,\chi_0+\cdots=\frac{\chi_0}{1-\lambda v\chi_0}
\end{equation}
which corresponds to the infinite summation of ring diagrams. Since $\lambda v\chi_0\sim q^{-2}$, the summed response is screened and gives $s^{\mathrm{RPA}}_\lambda(q)=q^2/2\omega_p(\lambda)+\order(q^4)$ for every $\lambda>0$. When using this in the adiabatic-connection expression for correlation energy, $[s^{\mathrm {RPA}}_\lambda(q)-s_{\mathrm{HF}}(q)]$ is dominated by $-s_{\mathrm{HF}}(q) \sim q$ as $q \to 0$ leading to $E_c\sim\int q^2\dd q \, q^{-2} q$, and thus the correlation energy is finite in the TDL.
If the expansion of $\chi_\lambda$ in orders of $\lambda v$ is truncated at the first order in $\lambda$ instead, $s_\lambda-s_{\mathrm{HF}}$ is then linear in $\lambda$ and, at leading order, scales as $q^{-1}$, such that the direct part of MP2 correlation energy $E_c^{(2)}\sim\int q^2\dd q\,q^{-2}\,q^{-1}=\int\dd q/q$ diverges logarithmically. We will revisit this power counting in the next section from the perspective of allowed excitations at small $q$.

\subsection{The logarithmic divergence of MP2}
\label{app:mp2div}

The logarithmic divergence of MP2 can also be understood by looking at allowed particle-hole excitations at small $q$. 
We use momenta in units of $\kF$, SPEs in units of $\kF^2$, and $E_c/N$ in units of Ha. A double excitation scatters the occupied pair $(\kk_1,\kk_2)$ to $(\kk_1+\qq,\kk_2-\qq)$, which gives the condition for a momentum $\qq$ connecting an occupied state to a virtual state as $\mathcal C(\qq)=\{\kk:k<1,\ |\kk+\qq|>1\}$.
Everything written from here on is in the limit of $q\to0$ unless otherwise stated, which corresponds to infinitely small excitation energies. The integral over $\int_{\mathcal C(\qq)}\dd\kk=\pi q+\order(q^3)$ gives the number of occupied states that an infinitesimal $\qq$ can excite. Dividing by the volume of the Fermi sphere, $4\pi/3$, gives the fraction of occupied states that can be excited by $\qq$ to be exactly the static non-interacting structure factor $s_{\mathrm{HF}}(q) = 3q/4 + \order(q^3)$.

The direct part of $E_c^{(2)}$ can be written as:\cite{GellMann1957}
\begin{align}
E_{\mathrm d}^{(2)} / N
&=\frac{-3}{16\pi^5}\int\frac{\dd\qq}{q^4}
\int_{\mathcal C(\qq)}\int_{\mathcal C(-\qq)}\dd\kk_1\dd\kk_2 \frac{1}{q^2+\qq\cdot(\kk_1-\kk_2)}
\label{eq:mp2direct}
\end{align}
where we have used just the kinetic orbital energies for $\Delta_{\kk_1,\kk_2}^{\kk_1+\qq,\kk_2-\qq}$, leading to: 
\begin{align}
\Delta_{\kk_1,\kk_2}^{\kk_1+\qq,\kk_2-\qq} = \frac12\bigl(|\kk_1+\qq|^2-k_1^2\bigr)+\frac12\bigl(|\kk_2-\qq|^2-k_2^2\bigr)=q^2+\qq\cdot(\kk_1-\kk_2).
\label{eq:kindenom}
\end{align}

Inspecting orders of $q$ from each component in \cref{eq:mp2direct}:
\begin{itemize}
    \item $q^2\dd q$ contribution from the differential $\dd\qq$
    \item $q^{-4}$ contribution from the Coulomb kernel
    \item each integral $\int_{\mathcal C(\qq)}\dd\kk$ contributing $q$ for $q \ll 1$ 
    \item orbital energy denominator contributes $q^{-1}$
\end{itemize}
Combining all the powers of $q$, one can see that 
\begin{align}
E_{\mathrm d}^{(2)} / N \propto \int q^2\dd q \cdot q^{-4} \cdot q^2 \cdot q^{-1}  =-\frac{2}{\pi^2}(1-\ln2)
\ln\frac{1}{q}+\cdots.
\label{eq:mp2log}
\end{align}
Since $\kF L=(3\pi^2N)^{1/3}$ at fixed density,
\begin{equation}
E_{\mathrm d}^{(2)} / N
=-\frac{2}{3\pi^2}(1-\ln2)\ln N+\cdots,
\label{eq:mp2N}
\end{equation}
which has been shown numerically in finite cell calculations of the UEG.\cite{SG2013} Higher orders of perturbation theory pile up $q^{-2}$ factors from the Coulomb kernel and therefore can never cure this divergence problem.

This derivation of small $q$ behavior is well known since Gell-Mann and Brueckner;\cite{GellMann1957} however, compared to the full MP2 correlation energy equation, two exchange-related contributions are neglected. The first one is the exchange self-energy contribution to the HF orbital energies that should be used in the energy denominator. With the exchange self energy contribution in \cref{eq:eps_hf} written as $-(\kF/\pi)f(k)$, $f(k)=1+\frac{1-k^2}{2k}\ln\bigl|\frac{1+k}{1-k}\bigr|$, the HF gap is $\Delta_{\mathrm{HF}}=q^2+\qq\cdot(\kk_1-\kk_2)+g_x$ with
\begin{equation}
g_x=\frac{1}{\pi\kF}\Bigl[f(k_1)-f(|\kk_1+\qq|)+f(k_2)-f(|\kk_2-\qq|)\Bigr],\qquad 0\le g_x\le\frac{4}{\pi\kF}.
\label{eq:app_gx}
\end{equation}
As $q \to 0$, $g_x$ goes to zero as $\mathcal{O}(q\ln (q^{-1}))$. Therefore, replacing $\Delta$ by $\Delta_{\mathrm{HF}}$ slows the divergence to $\mathcal{O}(\log(\log(N)))$, but does not remove it.\cite{osti_6967452} 

The second is the exchange part of the MP2 correlation energy:
\begin{align}
    E_{\mathrm x}^{(2)}/N
=\frac{3}{32\pi^5}\int\frac{\dd\qq}{q^2}\int_{\mathcal C(\qq)}\int_{\mathcal C(-\qq)}\dd\kk_1 \dd\kk_2\,\frac{1}{|\kk_1-\kk_2+\qq|^2}\,\frac{1}{q^2+\qq\cdot(\kk_1-\kk_2)},
\label{eq:mp2exch}
\end{align}
which replaces one of the Coulomb kernels from $v(q)$ to $v(q^\prime)$ where  $\qq^\prime = \kk_1-\kk_2+\qq$. This factor stays integrable as $q\to0$, so the count is $q^2\dd q\cdot q^{-2}\cdot q^{2}\cdot q^{-1}=q\,\dd q$, making $E^{(2)}_x$ infrared finite. Equivalently, the exchange contribution to the transition structure factor vanishes as $S_{\mathrm x}(q) \sim \order(q)$ in the limit of $q\to0$.

\subsection{Infrared behavior of second order perturbation theory with renormalized orbital energies}
\label{app:IR_BWshift}

In the language introduced above, \cref{eq:mccd_shift} can be written as the self-consistent equations:
\begin{align}
\delta\varepsilon_{\mathrm d}(k_1)&=\frac{1}{2\pi^4\kF^2}\int_{\kk_1\in\mathcal C(\qq)}\frac{\dd\qq}{q^4}\int_{\mathcal C(-\qq)}\frac{\dd\kk_2}{\tilde{\Delta}},
\label{eq:BWsd}\\
\delta\varepsilon_{\mathrm x}(k_1)&=-\frac{1}{4\pi^4\kF^2}\int_{\kk_1\in\mathcal C(\qq)}\frac{\dd\qq}{q^2}\int_{\mathcal C(-\qq)}\frac{\dd\kk_2}{q'^2\,\tilde{\Delta}},
\label{eq:BWsx}
\end{align}
where $\delta\varepsilon=\delta\varepsilon_{\mathrm d}+\delta\varepsilon_{\mathrm x}$, and $\tilde{\Delta}$ is the HF gap modified by these shifts, 
\begin{equation}
\tilde{\Delta}=\Delta_{\mathrm{HF}}+\delta\varepsilon(k_1)+\delta\varepsilon(k_2)
+\delta\varepsilon(|\kk_1+\qq|)+\delta\varepsilon(|\kk_2-\qq|).
\label{eq:gBW}
\end{equation}
We show that in the TDL, $\delta\varepsilon$ is bounded from below and thus $\tilde{\Delta}$ always remains positive, removing the $q^{-1}$ behavior of the denominator that causes MP2 to diverge.

Firstly, the bounds for $\delta\varepsilon$ only require looking at the direct part. In \cref{eq:BWsd,eq:BWsx}, one can see that $\delta\varepsilon_d$ carries a factor of $q^{-4}$ from the Coulomb kernel, whereas the exchange part $\delta\varepsilon_x$ contains $-\tfrac12q^{-2}q'^{-2}$ instead. Since
$\frac{1}{q^2q'^2}\le\frac12\Bigl(\frac1{q^4}+\frac1{q'^4}\Bigr)$,
$0\le-\delta\varepsilon_{\mathrm x}\le\tfrac12\delta\varepsilon_{\mathrm d}$, i.e.\ $\tfrac12\delta\varepsilon_{\mathrm d}\le\delta\varepsilon\le\delta\varepsilon_{\mathrm d}$. 

$\delta\varepsilon(k_1)$ on the left side of \cref{eq:BWsd} depends on both $\delta\varepsilon(k_1)$ itself and the shifts of the other orbitals  $\delta\varepsilon(k_2)$, $\delta\varepsilon(|\kk_1+\qq|)$, $\delta\varepsilon(|\kk_2-\qq|)$ on the right side. We therefore first derive an upper bound on the shift $\delta\varepsilon(k_2)$, which is valid for the other states as well, and after that the lower bound for $\delta\varepsilon(k_1)$. For the upper bound, any divergent behavior can only come from contributions of small $q$; therefore we can split $\delta\varepsilon(k_2)$ into contributions from two parts $q<1$ and $q\ge 1$ and set the converging $q\ge 1$ part as equal to some finite value $m$. Then for $q<1$, we can drop the shifts and exchange self energy contributions since they are non-negative and only enlarge the denominator, and split the kinetic $\Delta$ of \cref{eq:kindenom} into $\Delta_1=\tfrac12(|\kk_1+\qq|^2-k_1^2)$ and $\Delta_2=\tfrac12(|\kk_2-\qq|^2-k_2^2)$. Since $|\kk_2-\qq|>1$, $\Delta_2>\tfrac12(1-k_2^2)\ge\tfrac12(1-k_2)$, and the same condition requires $q>(1-k_2)/3$. At fixed $k_1$, the angular integral over $\kk_1$ becomes an integral over $\Delta_1$, which is non-zero only for $1-q<k_1<1$:
\begin{equation}
\int_{\mathcal C(\qq)}\frac{\dd\kk_1}{\tfrac12(1-k_2)+\Delta_1}
=\frac{2\pi}{q}\int_{1-q}^{1}\dd k_1\,k_1\ln\frac{1-k_2+q^2+2qk_1}{1-k_2+1-k_1^2}
\le\frac{2\pi}{q}\int_0^q\dd u\,\ln\frac{6q}{u}=2\pi(1+\ln6),
\label{eq:Jbound}
\end{equation}
with $u=1-k_1$. Integrating over $(1-k_2)/3<q<1$ gives
\begin{equation}
\delta\varepsilon(k_2)\le M(k_2)\equiv\frac{4(1+\ln6)}{\pi^2\kF^2}\Bigl(\frac{3}{|1-k_2|}-1\Bigr)+m.
\label{eq:Mdef}
\end{equation}

Now we can return to look at $\delta\varepsilon(k_1)$ given by \cref{eq:BWsd}. 
The integrand of \cref{eq:BWsd} is positive, so restricting its domain gives a lower bound. With $0<q_a<q_b<1$ and $0<\eta_a<\eta_b<q_0\equiv q_a/2$, the region
\begin{equation}
\mathcal D:\quad q_a<q<q_b,\qquad \hat\kk_1\cdot\hat\qq>\tfrac12,\qquad -\hat\kk_2\cdot\hat\qq>\tfrac12,\qquad \eta_a<1-k_2<\eta_b
\label{eq:boxD}
\end{equation}
lies inside the domain of \cref{eq:BWsd} for every hole with $1-k_1<q_0$. On $\mathcal D$ both particles lie at least $q_a^2/4$ above the Fermi surface, so every term of
$\tilde\Delta$ except $\delta\varepsilon(k_1)$ is bounded: $\Delta\le q_b(q_b+2)$, $g_x\le4/\pi\kF$,
$\delta\varepsilon(k_2)\le M(1-\eta_a)$, and
$\delta\varepsilon(|\kk_1+\qq|),\,\delta\varepsilon(|\kk_2-\qq|)\le M(1+q_a^2/4)$,
so $\tilde\Delta\le B+\delta\varepsilon(k_1)$ with
\begin{equation}
B\equiv q_b(q_b+2)+\frac{4}{\pi\kF}+M(1-\eta_a)+2M(1+q_a^2/4).
\end{equation}
With $\int_{\mathcal D}\dd\qq\,\dd\kk_2\,q^{-4}\ge\pi^2(1-\eta_b)^2(q_a^{-1}-q_b^{-1})(\eta_b-\eta_a)$ and $\delta\varepsilon\ge\tfrac12\delta\varepsilon_{\mathrm d}$,
\begin{equation}
\delta\varepsilon(k_1)\bigl[B+\delta\varepsilon(k_1)\bigr]\ge K\equiv\frac{(1-\eta_b)^2}{4\pi^2\kF^2}\bigl(q_a^{-1}-q_b^{-1}\bigr)(\eta_b-\eta_a),
\label{eq:selfconsistent}
\end{equation}
whose positive root gives
\begin{equation}
\delta\varepsilon(k_1)\ge\delta\varepsilon^*\equiv\sqrt{K+B^2/4}-\frac B2>0\qquad\text{for all }1-k_1<q_0.
\label{eq:sstar}
\end{equation}
$K$ and $B$ depend only on $r_s$, so $\delta\varepsilon^*(r_s)$ is a density-dependent bound.

For $q<q_0$, every hole that $\qq$ can excite lies within $q<q_0$ of the Fermi surface, so $\tilde\Delta\ge2\delta\varepsilon^*$. The power counting of \cref{eq:mp2direct} then becomes $q^2\dd q\cdot q^{-4}\cdot q^2\cdot q^0=\dd q$. The $q>q_0$ region carries no infrared singularity, so the logarithmic divergence is removed for every $r_s>0$.

\subsection{Infrared behavior of corrections beyond  CCSD}\label{app:IR_cc}
Corrections beyond CCSD can be obtained by considering a perturbative expansion of the similarity transformed Hamiltonian $\bar{H} = e^{-T}He^{T} = \bar{H}^{(0)} + \bar{H}^{(1)} + \bar{H}^{(2)} + \cdots$, such that $E^{(0)}$ corresponds to the CCSD energy, $E^{(1)} = 0$ and the first non-zero term $E^{(2)}$ gives the CCSD(2) correction. As mentioned in the main text, CCSD(2) includes contributions that involve triples and quadruples level excitations. The full correction can be written as:
\begin{align}
E^{(2)} &= E^{\mathrm{CCSD(2)}}_c - E^{\mathrm{CCSD}}_c = E^{\mathrm{CCSD(2)}}_\mathrm{T} + E^{\mathrm{CCSD(2)}}_\mathrm{Q}     \\
E^{\mathrm{CCSD(2)}}_\mathrm{T}&=\sum_{\substack{i<j<k\\ a<b<c}}\frac{\langle\mathbf{0}|(1+\Lambda)\bar H|\Phi_{ijk}^{abc}\rangle\,\langle\Phi_{ijk}^{abc}|\bar H|\mathbf{0}\rangle}{\tilde\eps_i+\tilde\eps_j+\tilde\eps_k-\tilde\eps_a-\tilde\eps_b-\tilde\eps_c} \label{eq:corr_T}\\
E^{\mathrm{CCSD(2)}}_\mathrm{Q}&=\sum_{\substack{i<j<k<l\\ a<b<c<d}}\frac{\langle\mathbf{0}|(1+\Lambda)\bar H|\Phi_{ijkl}^{abcd}\rangle\,\langle\Phi_{ijkl}^{abcd}|\bar H|\mathbf{0}\rangle}{\tilde\eps_i+\tilde\eps_j+\tilde\eps_k+\tilde\eps_l-\tilde\eps_a-\tilde\eps_b-\tilde\eps_c-\tilde\eps_d} \label{eq:corr_Q}
\end{align}
When the denominators use the HF SPEs, as in CCSDnm(2), these corrections have the same form as the triples and quadruple corrections in CC(2)PT(2) by Hirata \textit{et al.}\cite{Hirata2001} and CCSD(TQ-2) by  Eriksen \textit{et al}.\cite{Eriksen2014}

We first study the triples correction part. The $E^{\mathrm{CCSD(2)}}_\mathrm{T}$ correction can be compared to the triples level correction in the CCSD(T) approximation, where $\Lambda$ in the left vector is replaced by $T^\dagger$,\cite{Stanton1997} leading to the expression 
\begin{equation}
    E_{\mathrm{(T)}}=\sum_{\substack{i<j<k\\ a<b<c}}\frac{\langle\mathbf 0|T_2^\dagger V|\Phi_{ijk}^{abc}\rangle\,\langle\Phi_{ijk}^{abc}|VT_2|\mathbf 0\rangle}{\eps_i+\eps_j+\eps_k-\eps_a-\eps_b-\eps_c}
\end{equation}
which is known to diverge in the TDL.\cite{SG2013} The most divergent contribution contained in $E_{\mathrm{(T)}}$ can be written in the following form:
\begin{equation}
\sum_{\qq}v(q)^2\sum_{\kk_k\in\mathcal C(\qq)}\ \sum_{\kk_i\kk_j\kk_a\kk_b}
\frac{|t^{(2)}|^2}{\eps_i+\eps_j+\eps_k-\eps_a-\eps_b-\eps_c}
\label{eq:ET_smallq}
\end{equation}
where $\qq = \kk_c - \kk_k$ is the infinitely small momentum transfer. Here $t^{(2)}$ is the doubles amplitude from CCSD and contains proper screening, so is $\sim q^0$. The energy denominator is also $\sim q^0$ regardless of $\tilde{\varepsilon}$ or $\varepsilon$ used, since the $\Delta_{ij}^{ab}$ part is finite. So the overall power counting is $\int q^2\dd q\cdot q^{-4} \cdot q \sim \order(\ln q)$, as also shown in Ref.~\citenum{Neufeld2023}. For CCSD(cT), CCSD(2), and CCSDnm(2) however, the main difference is that the right factor in \cref{eq:corr_T} keeps the connected term $\tfrac12VT_2^2$, which dresses one of the $v(q) \to\ v(q)\Bigl[1+2\sum_{m}t^{ec}_{mk}\Bigr]$. The term in the bracket is the same combination that is contained in ring-CCD and vanishes as $\order(q)$ as $q\to0$, so the overall power counting becomes $\int q^2\dd q\cdot q^{-3} \cdot q \sim \order(q)$, and these triples correction methods are finite.

Next we look at the quadruples contribution in CCSD(2) and CCSDnm(2). In this work the quadruples correction is calculated using the factorization approximation 
\begin{equation}
E^{\mathrm{CCSD(2)}}_\mathrm{Q}\approx\frac{1}{2}\sum_{\substack{i<j\\ a<b}}\sum_{\substack{k<l\\ c<d}}\langle\mathbf{0}|\Lambda|\Phi_{ij}^{ab}\rangle\,
\frac{\langle\Phi_{ij}^{ab}|\bar W|\Phi_{ijkl}^{abcd}\rangle}{\tilde\eps_k+\tilde\eps_l-\tilde\eps_c-\tilde\eps_d}\,
\langle\Phi_{ijkl}^{abcd}|\bar H|\mathbf{0}\rangle ,
\label{eq:factorized_Q}
\end{equation}
to reduce the computational cost of the quadruples term to $\order(N_{\mathrm{vir}}^6)$, comparable to the $\order(N_{\mathrm{occ}}^3N_{\mathrm{vir}}^4)$ cost of the triples term. This is the main difference between the implementation of CCSDnm(2) in this work compared to the CC(2)PT(2) and CCSD(TQ-2) formalisms.\cite{Hirata2001, Eriksen2014} Here $\bar W$ is the two-body part of the similarity transformed Hamiltonian $\bar H$.\cite{Gwaltney2000} We can again count the orders of infinitely small momentum transfer $\qq = \kk_c - \kk_k = \kk_l - \kk_d$. The first term in \cref{eq:factorized_Q} contains $\order(q^0)$. The counting of the second term depends on whether renormalized SPEs or HF SPEs are used: with HF SPEs, this is the same as the bare MP2 doubles amplitudes and is $\order(q^{-3})$; with renormalized SPEs it is $\order(q^{-2})$. The most singular part of the third term looks like $t^{(2)}\;t^{(2)}\;v(q)\Bigl[1+2\sum_{m}t^{fc}_{mk}\Bigr]$ and therefore scales as $\order(q^{-1})$. So the overall scaling is $\int q^2\dd q\cdot q^{2}\cdot q^{-3}\cdot q^{-1} \sim \order(q)$ for CCSDnm(2) and $\int q^2\dd q\cdot q^{2}\cdot q^{-2}\cdot q^{-1}\sim \order(q^2)$ for CCSD(2), and both are finite in the TDL. However, we mention in passing that although Gwaltney and Head-Gordon reported the error of the factorization approximation in CCSD(2) to be in the $\mu$Ha range for molecules,\cite{Gwaltney2001} it is unclear whether it transfers similarly for metallic systems.

\section{Static and dynamic response using renormalized orbital energies}
\label{app:response}

The static limit of the Lindhard response is \begin{equation}
\chi(\qq,0)=-\frac4\Om\sum_\kk\frac{n_\kk(1-n_{\kk+\qq})}{\varepsilon_{\kk+\qq} -\varepsilon_{\kk}}.
\end{equation}
With the original kinetic orbital energies, $\chi(\qq\to0,0) = -k_F/\pi^2$ and we have $\epsilon^{-1}(q,0)\simeq\frac{\pi q^2}{4 k_{\mathrm{F}}}$. With renormalized SPEs, however, at small $q$ the denominator remains finite at $g$. Therefore 
\begin{equation}
    \chi(\qq,0)\simeq-\frac4g\cdot\frac n2\,s_{\mathrm{HF}}(q)=-\frac{3n}{2\kF}\,\frac qg,
\end{equation}
where again the fraction of occupied orbitals that a transfer $\qq$ can excite is $s_{\mathrm{HF}}(q)$, and therefore 
$\frac1\Om\sum_\kk n_\kk(1-n_{\kk+\qq})=\frac n2\,s_{\mathrm{HF}}(q)\simeq\frac{3n}{8}\,\frac{q}{\kF}$.
The small $q$ behavior of $\epsilon^{-1}$ then becomes:
\begin{align}
\epsilon(q,0)&\simeq1+\frac{4\pi}{q^2}\cdot\frac{3n}{2\kF}\,\frac qg=1+\frac{2\kF^2}{\pi g\,q}\\
\epsilon^{-1}(q,0)&\simeq\frac{\pi g}{2\kF^2}\,q 
\end{align}
The static behavior is still perfect screening, but only with $\mathcal{O}(q)$ instead of $\mathcal{O}(q^2)$. 

\begin{figure}[H]
    \centering
    \includegraphics[width=0.5\linewidth]{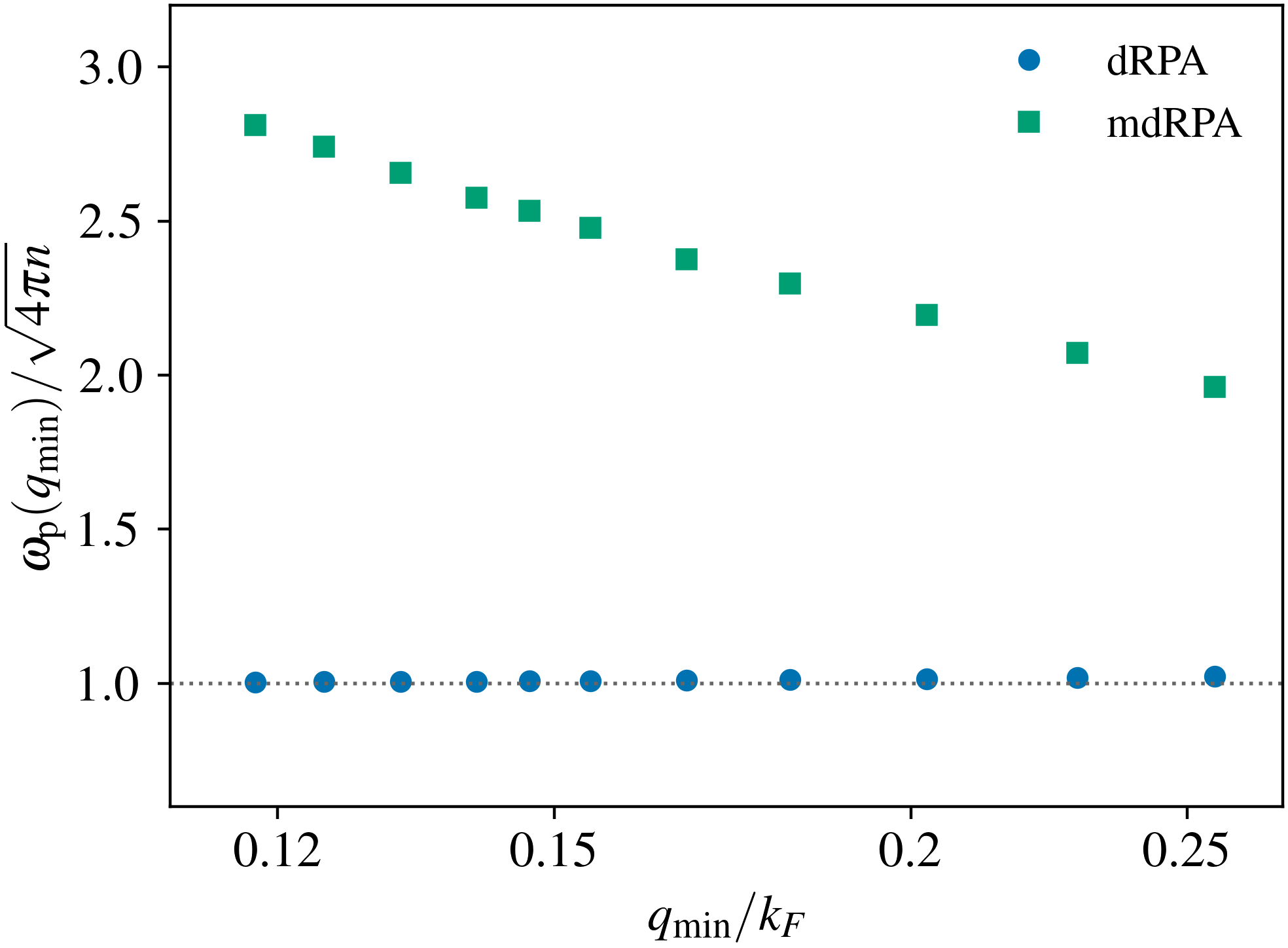}
    \caption{Plasmon frequency at the smallest momentum transfer $q_{\min}$ of each cell ($N=502$--$5120$), for dRPA with and without SPE renormalization. Here only the kinetic part of the SPEs is used. The dotted line shows the exact long-wavelength plasmon frequency $\omega_p=\sqrt{4\pi n}$.}
    \label{fig:app_response}
\end{figure}

The dynamical side is a different story. $\omega_p$ is the plasmon frequency defined as $\epsilon(q,\omega_p) = 1 - \frac{4\pi}{q^2}\chi(q,\omega_p) = 0$. For the kinetic orbital energies, in the long-wavelength limit, $\omega_p = \sqrt{4\pi n}$. With renormalized SPEs, $\varepsilon_{\kk+\qq} - \varepsilon_{\kk} = \kk\cdot\qq + q^2/2 + g$, and therefore
\begin{equation}
\epsilon(q,\omega)\simeq1-\frac{4\pi}{q^2}\cdot\frac{n}{\omega^2}\left[q^2 + \frac{3q\cdot g}{2 k_F}\right]
\end{equation}
resulting in 
\begin{equation}
    \omega_p^2 = 4\pi n \left(1 + \frac{3g}{2qk_F} \right).
\end{equation}
The plasmon frequency on a gapped orbital energy spectrum diverges in the $q\to0$ limit, which is shown in \cref{fig:app_response}.

\section{Effect of gapped orbital energy spectrum for 2D UEG and jellium surface}
\label{app:2d}
Apart from bulk metals, \textit{ab initio} methods are also used to calculate processes that happen on a metal surface, which has 2D periodic boundary conditions instead of 3D. The most important difference is that the Coulomb kernel in 2D UEG, $v(q)=2\pi/q$, is less singular in $q$, and thus the MP2 energy does not diverge.  Here we repeat the analysis of \cref{app:response} for the 2D
UEG with a gapped SPE spectrum, to inspect the dependence of the conclusions on dimensionality.

We start by writing the HF static structure factor in 2D:
\begin{equation}
\frac1\Om\sum_\kk n_\kk(1-n_{\kk+\qq})
=\frac{N(0)}{2}\int_{-\pi/2}^{\pi/2}\frac{\dd\theta}{2\pi}\,\kF q\cos\theta
=\frac{\kF q}{2\pi^2}
=\frac n2\,s_{\mathrm{HF}}(q),
\label{eq:count2d}
\end{equation}
where $n=\kF^2/2\pi$ and $N(0)=1/\pi$ is the density of states at the Fermi level. With kinetic SPEs, the static Lindhard function is equal to $-N(0)$ for $q\leq 2k_F$, so $\epsilon(q,0)=1-v(q)\chi(\qq,0)=1+2/q$ and $\epsilon^{-1}(q,0)\simeq q/2$, which is the perfect screening result.\cite{Giuliani_Vignale_2005} With the renormalized SPEs causing $\tilde\eps_{\kk+\qq}-\tilde\eps_\kk = g$ at small $q$, the Lindhard function is then:
\begin{equation}
    \chi(\qq,0)=-\frac4\Om\sum_\kk\frac{n_\kk(1-n_{\kk+\qq})}{g} \approx -\frac4g\cdot\frac n2\,s_{\mathrm{HF}}(q)=-\frac{2\kF}{\pi^2}\,\frac qg
\end{equation}
The dielectric function then behaves as:
\begin{equation}
\epsilon(q\to0,0)\simeq1+\frac{2\pi}{q}\cdot\frac{2\kF}{\pi^2}\,\frac qg=1+\frac{4\kF}{\pi g},
\end{equation}
and $\epsilon^{-1}$ becomes a finite constant instead of vanishing at long wavelengths. 

On the dynamic side, the plasmon frequency from the kinetic SPEs for the 2D UEG is $\omega_p^2 = k_F^2q$.\cite{Giuliani_Vignale_2005} Once a gap is introduced, the long-wavelength behavior of the dynamic Lindhard function becomes:
\begin{equation}
\tilde\chi(\qq,\omega)\simeq\frac4\Om\sum_\kk n_\kk(1-n_{\kk+\qq})\,\frac{g}{\omega^2-g^2}
=\frac{2n g\,s_{\mathrm{HF}}(q)}{\omega^2-g^2},
\end{equation}
and the plasmon frequency becomes:
\begin{equation}
\omega_p^2(q\to0)=g^2+v(q)\,2ng\,s_{\mathrm{HF}}(q)=g^2+\frac{4g\kF}{\pi}.
\end{equation}
We can see that in contrast to the 3D UEG discussed in \cref{app:response}, the introduction of a gap in the orbital energies affects both the static and dynamic response properties in the long-wavelength limit of the 2D UEG: perfect screening is broken on the static side, and the plasmon frequency becomes finite instead of vanishing.

Next, we consider a metal surface, where the energetic consequences of the plasmon frequency affected by the orbital energy gap appear. Langreth and Perdew derived the small $q$ contribution to the exchange-correlation part of the surface energy $\gamma_{xc}$ of a metallic interface as:
\begin{equation}
    \lim_{q\to0} \gamma_{xc}(q) = \frac{k_F q}{4 \pi} \left[\omega_s(q) - \frac{\omega_p(q)}{2} \right]
\end{equation}
where $\omega_s = \omega_p/\sqrt{2}$ is the surface plasmon frequency.\cite{Langreth_ExchangecorrelationEnergyMetallic1977a}

The contribution from the exchange part $\gamma_x(q)$ is not affected by the plasmon frequency. The correlation part $\gamma_{c}(q)$, with $\omega_p = \sqrt{4\pi n}$ from kinetic SPEs is:
\begin{equation}
\lim_{q\to0} \gamma_{c}(q) = \frac{k_F q}{4 \pi}\left(\frac{1}{\sqrt2}-\frac12\right)\omega_p - \gamma_x(q)
\end{equation}
With the gap, $\omega_p^2 = 4\pi n\bigl(1 + \tfrac{3g}{2qk_F}\bigr)$ and 
\begin{equation}
     \lim_{q\to0} \tilde\gamma_{c}(q) \simeq \frac{k_F}{4 \pi}\left(\frac{1}{\sqrt2}-\frac12\right)\omega_p\sqrt{\frac{3g}{2k_F}}\; q^{1/2} - \gamma_x(q).
\end{equation}
Therefore, the gap in the orbital energies overestimates the surface correlation energy at small $q$.

\section{Removing mosaic terms from CCSD amplitude equations}
\label{app:nmccd}

To understand the effect of the renormalized SPEs for the CCSD correlation energy, we test how removing the mosaic term in the CCSD amplitude equation (which we will refer to as no-mosaic CCD, or nmCCD) affects the computed correlation energy. The results are shown below in \cref{tab:fold_prod}. One can see that nmCCD increases the correlation energy over CCSD at all computed $r_s$ values, with the enhancement stronger at lower densities. The number of iterations required to converge nmCCD also increases dramatically as $r_s$ increases, while CCSD stays fairly constant; in fact, in some cells of other $N$ we found that nmCCD does not converge at these densities, which is consistent with what Scuseria \textit{et al.} found in Ref.~\citenum{Scuseria2013}.

\begin{table}[H]
\caption{Correlation energy $E_c/N$ (mHa) of CCSD and nmCCD at different $r_s$ in the $N=628$ cell with $\chi^2=4$, and the number of iterations to convergence with the Direct Inversion in the Iterative Subspace (DIIS) solver.}
\label{tab:fold_prod}
\begin{ruledtabular}
\begin{tabular}{ccccc}
 & \multicolumn{2}{c}{$E_c/N$ (mHa)} & \multicolumn{2}{c}{Iterations}\\
\cline{2-3}\cline{4-5}
$r_s$ & CCSD & nmCCD & CCSD & nmCCD\\
\hline
1 & $-47.03$ & $-50.80$ & 15 & 22\\
2 & $-33.68$ & $-39.23$ & 14 & 30\\
3 & $-26.63$ & $-33.16$ & 15 & 38\\
4 & $-22.14$ & $-29.33$ & 16 & 48\\
5 & $-19.00$ & $-26.79$ & 15 & 120\\
\end{tabular}
\end{ruledtabular}
\end{table}

To verify that this is not a limitation of the optimizer, we perform a stability test of the nmCCD amplitude equation in comparison to the CCSD amplitude equation following Ref.~\citenum{Szakacs_StabilityConditionsCoupled2008}. The CCSD amplitude equation can be written as a residual,
\begin{equation}
\mathbf R(\mathbf T)=\mathbf D(\mathbf T)\circ\mathbf T+\mathbf v+\mathbf N(\mathbf T)=0,
\label{eq:app_R}
\end{equation}
where $\mathbf D(\mathbf T)$ is the energy denominator, $\mathbf v$ is the driving term $\langle ij\|ab\rangle$, and $\mathbf N(\mathbf T)$ collects the ladder, ring and crossed-ring contractions. One can then compute the Jacobian of $\mathbf{R}$ with respect to $\mathbf{T}$ at the converged amplitude $\mathbf T^*$
\begin{equation}
    \mathbf J=\frac{\partial \mathbf R}{\partial \mathbf T}\Big|_{\mathbf T^*}
\end{equation}
and if the smallest eigenvalue $\lambda_{min}$ of $\mathbf J$ goes to zero, there is no solution.

\begin{figure}[H]
    \centering
    \includegraphics[width=0.4\linewidth]{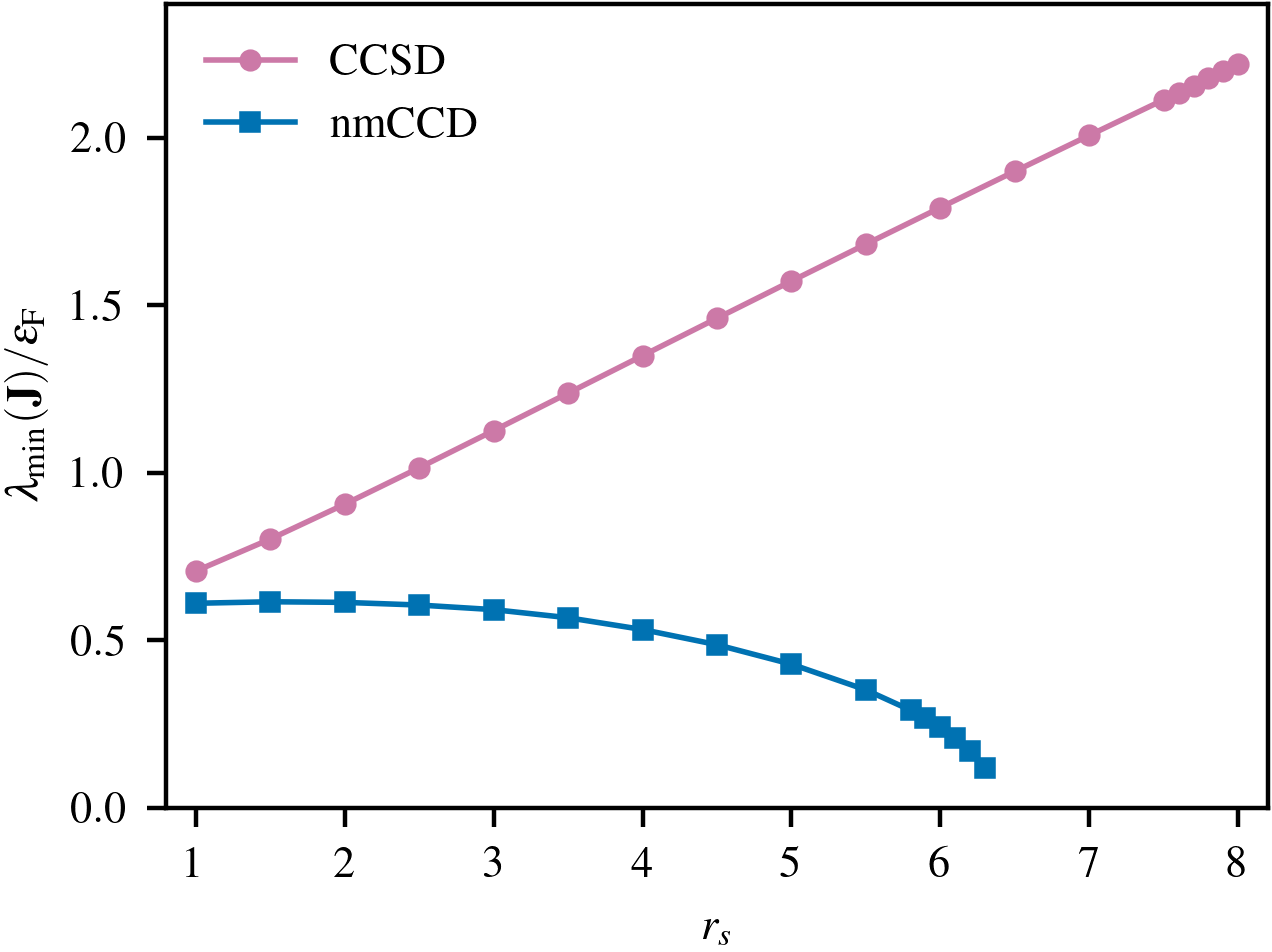}
    \caption{Lowest real eigenvalue $\lambda_{\min}$ of $\mathbf J$ scaled by the Fermi energy $\varepsilon_F$ at the converged amplitudes for every $r_s$. The cell used here is $N=54$, $\chi^2=2$.}
    \label{fig:jacobian}
\end{figure}

\cref{fig:jacobian} shows the smallest eigenvalue $\lambda_{\min}$ of the Jacobian for CCSD and nmCCD for different $r_s$ values. Since the eigenvalues of $\mathbf J$ are energies which depend on $r_s$, we scale $\lambda_{\min}$ by the characteristic energy scale $\varepsilon_F$ for each density. One can see that $\lambda_{\min}$ for CCSD is well above zero for all metallic $r_s$ values considered here; however, $\lambda_{\min}$ approaches zero for nmCCD at around $r_s = 6.3$ and the amplitude equation no longer converges. 

\section{Plasmon frequency from EOM-CC}
\label{app:eom_mosaic}

The plasmon frequency of the UEG is a pole of the density response $\chi(\mathbf q,\omega)$, which appears as a peak in the dynamic structure factor $s(\mathbf q,\omega)$:
\begin{align}
\chi(\mathbf q,\omega) &= \frac1\Omega\sum_n|\langle\Psi_n|\rho_{\mathbf q}|\Psi_0\rangle|^2\Big[\frac1{\omega-\omega_n+i\eta}-\frac1{\omega+\omega_n+i\eta}\Big] \\
s(\mathbf q,\omega) &= -\frac1{\pi n }\,\mathrm{Im}\,\chi(\mathbf q,\omega) = \frac1N\sum_n|\langle\Psi_n|\rho_{\mathbf q}|\Psi_0\rangle|^2 \delta(\omega - \omega_n) \label{eq:dyn_S}
\end{align}

Equation-of-motion coupled-cluster (EOM-CC) theory is used to calculate the correlated ground state $|\Psi_0\rangle$ and excited state $|\Psi_n\rangle$ from the mean field wavefunction $|\Phi\rangle$. The central quantity is the similarity transformed Hamiltonian $\bar H = e^{-\hat{T}}He^{\hat{T}}$, which also defines the ground state coupled cluster energy $E_{CC}=\langle\Phi|\bar H|\Phi\rangle$. $\bar H$ is non-Hermitian, therefore the CC ground state on the ket side $|\Psi_0\rangle = e^{\hat{T}}|\Phi\rangle$ and the bra side $\langle\tilde\Psi_0| = \langle\Phi|(1+\Lambda)e^{-\hat{T}}$ are generally different, with $\langle\tilde\Psi_0|$ determined by solving the Lambda-equation
\begin{equation}
\langle\Phi|(1+\Lambda)\bar H = E_{CC}\langle\Phi|(1+\Lambda) \quad ; \quad
\Lambda = \sum_{ia}\lambda_{i}^{a}\, a_i^\dagger a_a + \tfrac14\sum_{ijab}\lambda_{ij}^{ab}\, a_i^\dagger a_j^\dagger a_b a_a. 
\end{equation}
EOM-CCSD truncates the cluster operator to only single and double excitations, $\hat{T} = T_1 + T_2$. Since $T_1 = 0$ for the UEG, only $T_2$ is used to form the similarity-transformed Hamiltonian, and EOM-CCSD is equivalent to EOM-CCD. In EOM-CC2 and EOM-mCC2, the $T_2$ is taken to be the amplitude from second-order perturbation theory instead, and $\bar{H}$ is defined through linear response.\cite{Christiansen1995} 

The excited states, including single and double excitations, can be written in EOM-CC theory as $|\Psi_n\rangle = R_n e^{T}|\Phi\rangle$ and $\langle\tilde\Psi_n| = \langle\Phi|L_n e^{-T}$, with
\begin{equation}
    R = \sum_{ia} r_i^a\,a_a^\dagger a_i + \tfrac14\sum_{ijab} r_{ij}^{ab}\,a_a^\dagger a_b^\dagger a_j a_i \quad;\quad \langle\Phi|L_mR_n|\Phi\rangle=\delta_{mn}
\end{equation}
and the excitation energies are determined by the non-symmetric eigenproblem $(\bar H-E_{CC})\mathbf R = \mathbf R\,\bm\omega$.

Plugging the CC wavefunctions into \cref{eq:dyn_S}, one can write 
\begin{align}
    s(\mathbf q,\omega) &= -\frac1{\pi N}\,\mathrm{Im}\,\langle\tilde\Psi_0|\rho_{-\mathbf q}\,(\omega+i\eta-H+E_{CC})^{-1}\,\rho_{\mathbf q}|\Psi_0\rangle \\
    &= -\frac1{\pi N}\,\mathrm{Im}\sum_{n} \frac{\langle\tilde\Psi_0|\rho_{-\mathbf q}|\Psi_n\rangle\,\langle\tilde\Psi_n|\rho_{\mathbf q}|\Psi_0\rangle}{\omega+i\eta-\omega_n}
     = -\frac1{\pi N}\,\mathrm{Im}\sum_{n} \frac{f_n}{\omega+i\eta-\omega_n},
\end{align}
where the left and right transition densities are $\mathcal{T}^L = \langle\tilde\Psi_0|\rho_{-\mathbf q}|\Psi_n\rangle$ and $\mathcal{T}^R = \langle\tilde\Psi_n|\rho_{\mathbf q}|\Psi_0\rangle$, and their product is the transition strength $f_n$. The plasmon frequency corresponds to a bright state with the largest $|f_n|$. In practice, since the large 2h2p excitation space makes $\bar{H}$ too large to diagonalize, we use a Lanczos-type algorithm to evaluate $s(\mathbf q,\omega)$.\cite{Seidler2010,Coriani2012JCTC,Coriani2012PRA}

A simple approximation to full EOM-CCSD can be obtained by truncating the excitation space to single excitations only, leading to EOM(S)-CCSD.\cite{Berkelbach2018,Rishi2020} Here the excitation energy is obtained simply by solving the eigenvalue problem in the single excitation space, which has the following form:
\begin{equation}
\langle\Phi_i^a|\bar{H} - E_{CC}|\Phi_j^b\rangle=\bar F_{ab}\,\delta_{ij}-\bar F_{ji}\,\delta_{ab}+\bar W_{jabi}
\end{equation}
where $\bar W_{jabi}=\langle ja\|bi\rangle+\sum_{kc}\langle jk\|bc\rangle\,t_{ki}^{ca}.$ The Fock operators are dressed as:
\begin{equation}
\bar F_{ab}=F_{ab}-\frac12\sum_{klc}\langle kl\|bc\rangle\,t_{kl}^{ac},\qquad
\bar F_{ji}=F_{ji}+\frac12\sum_{kcd}\langle jk\|cd\rangle\,t_{ik}^{cd},
\label{eq:app_fbar}
\end{equation}
which is the excited-state version of the renormalization brought by the mosaic term in the ground-state amplitude equation. 

EOM(S) can also be defined for CCSD variants that include only a subset of terms in the amplitude equation, leading to variants such as EOM(S)-rCCD. Furthermore, we follow the naming convention in Ref.~\citenum{Rishi2020} and use EOM(Sf) to define $\bar{H} - E_{CC}$ using the bare Fock matrix instead of the dressed one in \cref{eq:app_fbar}. We can thus define the following list of methods that remove the effect of the renormalized SPEs (the mosaic term in ground-state CCSD) at different stages:
\begin{itemize}
    \item EOM(S)-CCSD: full inclusion of the mosaic terms in both the ground state amplitude and the similarity-transformed Hamiltonian
    \item EOM(Sf)-CCSD: the ground state amplitude contains the mosaic term effects, but the similarity-transformed Hamiltonian doesn't
    \item EOM(Sf)-nmCCD: mosaic terms are removed from the ground state amplitude equation, and thus do not enter the similarity-transformed Hamiltonian, which can be written as: 
    $$\langle\Phi_i^a|\bar H - E_{CC}|\Phi_j^b\rangle = F_{ab}\delta_{ij} - F_{ji}\delta_{ab} + \bar W_{jabi}[t^{\rm nm}].$$
    \item EOM(Sf)-rCCD: the ground state amplitude equation only includes the ring term, and the similarity transformed Hamiltonian is evaluated using the bare Fock matrix. It has been established in Refs.~\citenum{Berkelbach2018, Rishi2020} that this is equivalent to time-dependent Hartree-Fock (TDHF) or RPA. 
\end{itemize}

\begin{figure}[H]
    \centering
    \includegraphics[width=0.9\linewidth]{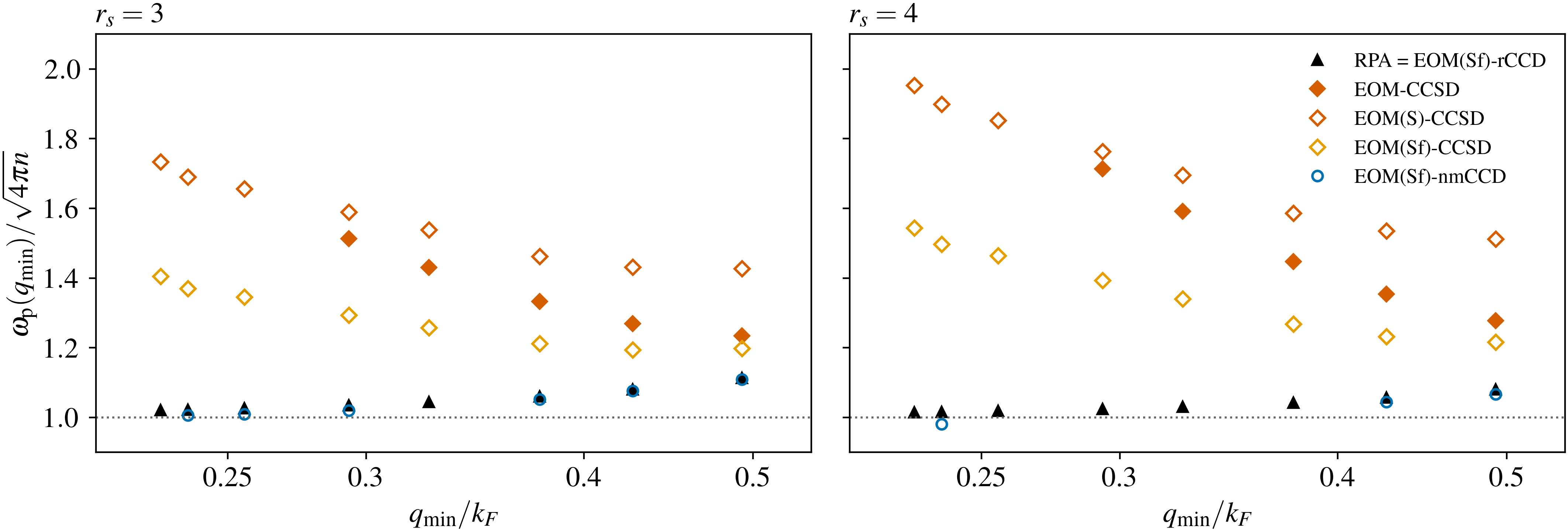}
    \caption{Plasmon frequency at $q_{\min}$ of each cell ($N=70$--$700$, $\chi^2=4$) calculated from the singles-only EOM blocks (open markers) explained in the text, compared to full EOM-CCSD (filled markers). For EOM-CCSD, we show results only up to $N=332$, since the excitation energy acquires a non-negligible imaginary part for larger cells. EOM(Sf)-nmCCD is only shown for the cells in which ground-state nmCCD converges.}
    \label{fig:app_eom_singles}
\end{figure}

In \cref{fig:app_eom_singles}, we show the plasmon frequencies predicted by these methods compared with EOM-CCSD. First, comparing EOM-CCSD and EOM(S)-CCSD shows that the plasmon frequency is consistently lowered when evaluated in the space of both single and double excitations. This can be understood as the single excitation plasmon mode hybridizing with lower energy 2h2p continuum states.\cite{PhysRevLett.122.226402} However, it is clear by looking at the plasmon frequencies of EOM(S)-CCSD that even when the plasmon state is only of single-excitation character, the overestimation of the excitation energy still persists. This is in contrast to the viewpoint of Ref.~\citenum{PhysRevLett.122.226402}, which attributes the overestimation of plasmon frequencies in EOM-CCSD to the double-excitation character of the plasmon state. Removing the effect of the mosaic terms in $\bar{H}$, as in EOM(Sf)-CCSD, lowers the plasmon frequencies, but they remain higher than those of RPA. Only by removing the effect of the mosaic terms in both the ground state and the similarity-transformed Hamiltonian, as in EOM(Sf)-nmCCD, will the plasmon frequencies recover RPA.

\section{Details for UEG calculations}\label{app:det_ueg}
For the UEG calculations performed in this paper, we use closed-shell systems of $N$ electrons in a simple cubic cell of side $L = r_s(4\pi N/3)^{1/3}$. The basis consists of plane waves with momenta $\kk = (2\pi/L)(\mathbf n + \mathbf t)$, $\mathbf n\in\mathbb Z^3$, where the twist $\mathbf t=(\tfrac14,\tfrac14,\tfrac14)$ shifts the $k$-point to be centered around the Baldereschi point\cite{baldereschi_meanvalue_1973} to smoothen convergence towards the thermodynamic limit (TDL). $N$ is chosen to be the magic number fillings for the Baldereschi point, $N=14, 34, 70,\ldots,2998$ for energies and up to $N=8388$ for response properties. The occupied HF orbital energies used include a Madelung constant correction $v_{\mathrm{M}}= 2.837297/L$ of the simple-cubic lattice to account for the $\qq=0$ exchange term.

\subsection{CBS limit extrapolation}
\begin{figure}[H]
    \centering
    \includegraphics[width=0.5\linewidth]{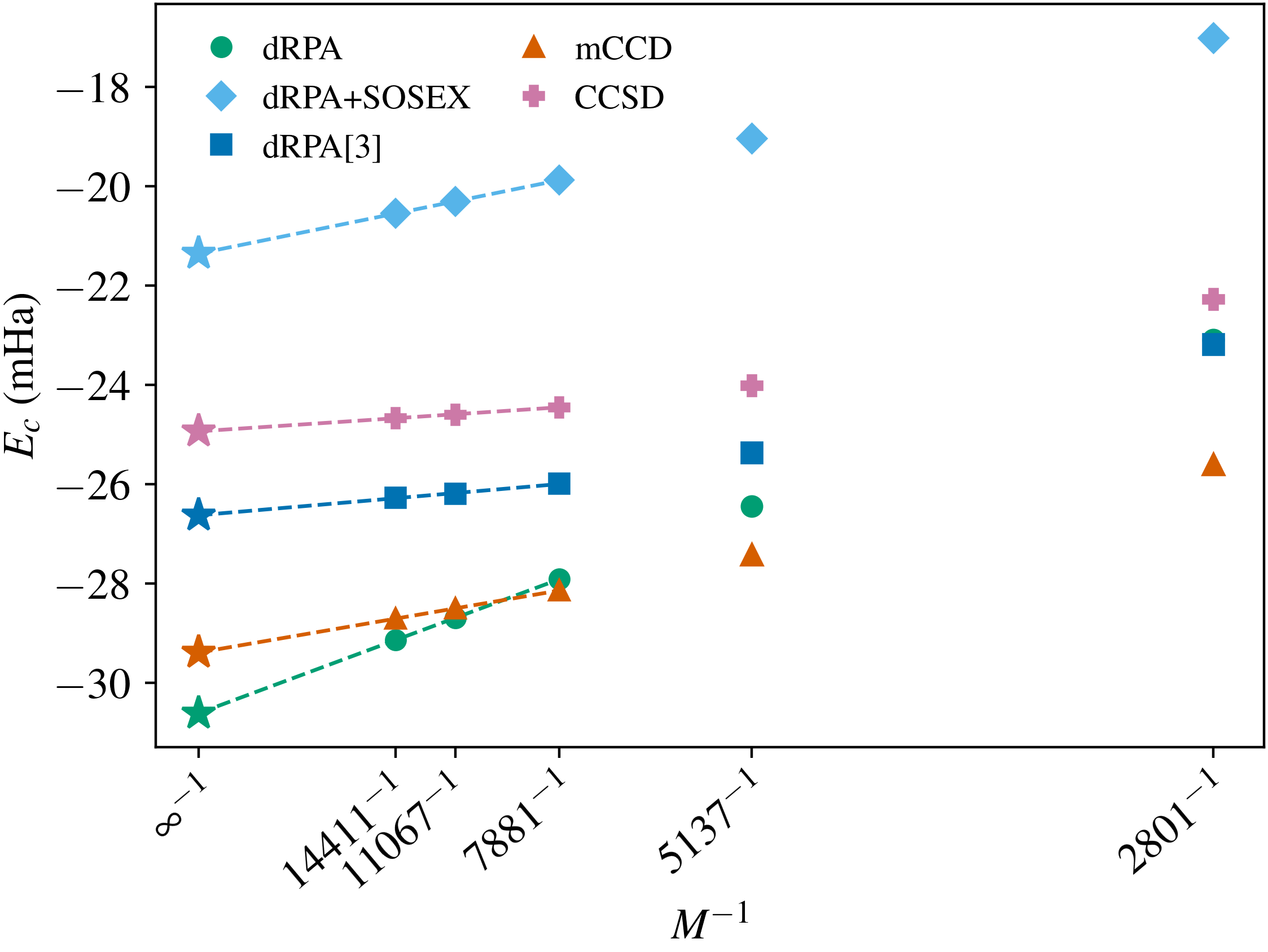}
    \caption{Correlation energies from different methods extrapolated to the complete basis set limit with $M^{-1}$ form, for the $N = 700$ cell, $r_s = 4$.}
    \label{fig:app_cbs}
\end{figure}

For a consistent treatment of the complete basis set (CBS) limit for cells with different $N$, we use the kinetic-energy cutoff as a proxy for the basis set size:
\begin{equation}
|\mathbf n|^2\le\chi^2\,n_F^2 ,
\label{eq:chi2}
\end{equation}
where $n_F^2$ is the largest $|\mathbf n|^2$ among the occupied orbitals, $\chi^2$ fixes the unoccupied space as a multiple of the Fermi energy, and $M(\chi^2,N)$ denotes the total number of spatial orbitals. For smaller cells ($N \leq 700$), we compute the correlation energy at $\chi^2 = 8,\ 10,\ 12$ and extrapolate linearly in $1/M$\cite{PhysRevB.86.035111} to obtain the CBS limit at each $N$, as shown in \cref{fig:app_cbs}. For $N > 700$, we use a $1/M$ extrapolation from $\chi^2 = 4,\ 6,\ 8$, then add the $E^{\mathrm{CBS}}(\chi^2=8,10,12) - E^{\mathrm{CBS}}(\chi^2=4,6,8)$ of the $N=700$ cell to obtain the CBS energy at each $N$. For triples correction methods, we extrapolate the increment of each method over CCSD, $E_X - E_{CCSD}$ using a $1/M$ form over $\chi^2 = 8,\ 10,\ 12$ for $N\leq332$, and CBS estimates for larger $N$ are computed using $\chi^2 = 4,\ 6$ extrapolation plus a $E^{\mathrm{CBS}}(\chi^2=8,10,12) - E^{\mathrm{CBS}}(\chi^2=4,6)$ correction at $N=332$.

\subsection{TDL extrapolation}
\begin{figure}[H]
    \centering
    \includegraphics[width=0.9\linewidth]{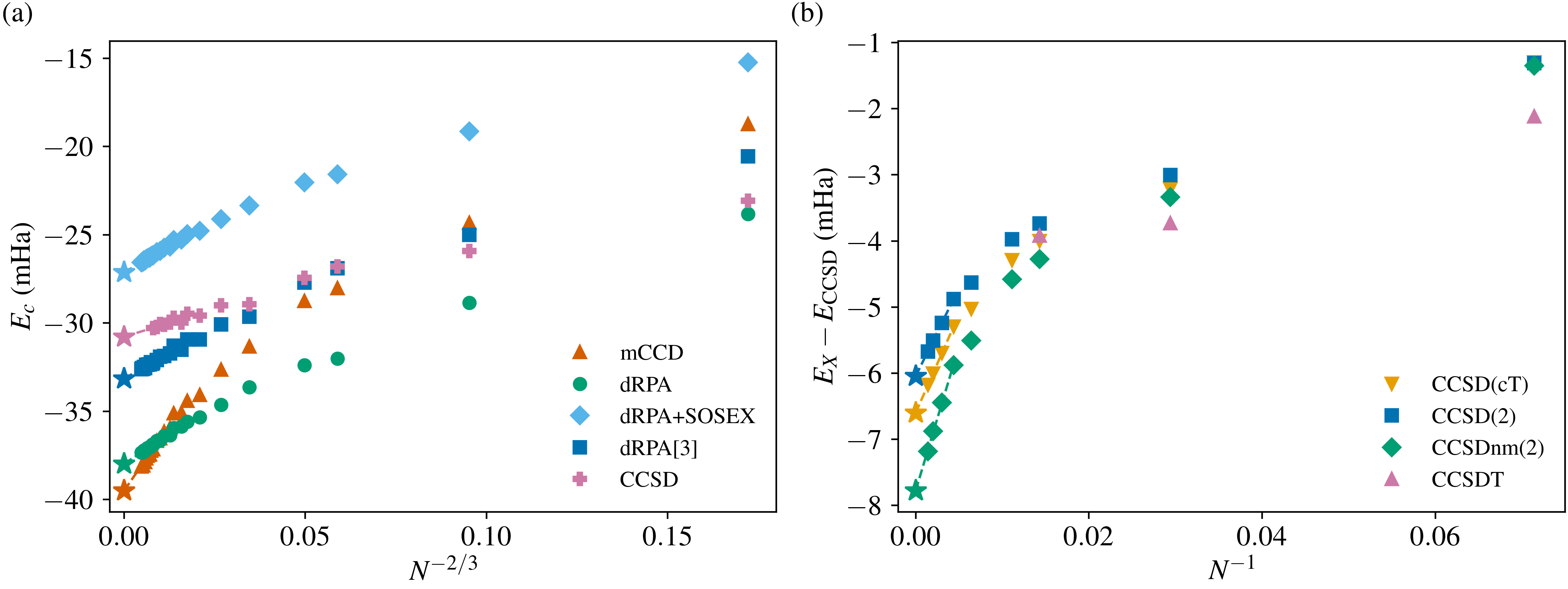}
    \caption{TDL extrapolation for the $r_s = 3$ UEG of (a) mCCD, dRPA-related methods, and CCSD correlation energy and (b) increment of CCSD(cT), CCSD(2), CCSDnm(2), and CCSDT over CCSD.}
    \label{fig:app_tdl}
\end{figure}

The CBS-extrapolated correlation energies for each $N$ are then used to obtain the correlation energy in the TDL. For mCCD, dRPA-based methods, and CCSD, cells with $N\ge700$ are used to extrapolate to the TDL with an $N^{-2/3}$ fit, as shown in \cref{fig:app_tdl}.\cite{Masios2023,Neufeld2023} For higher-order CC methods, similar to Ref.~\citenum{Neufeld2023} we extrapolate the increment of each method over CCSD, $E_X - E_{CCSD}$, in $1/N$ over the four largest cells, as shown in \cref{fig:app_tdl}(b), and add it to the CCSD TDL correlation energy to obtain the TDL estimate for each method. Due to the prohibitive computation and storage cost, reliable CBS-limit correlation energies for CCSDT can only be achieved for $N \leq 70$, and therefore a TDL value cannot be estimated with confidence. We note that the CCSDT TDL estimate reported in Ref.~\citenum{Neufeld2023} is likely underestimated, given how the correlation energy of other triples-correction methods changes with $N$.

\section{CC results for UEG}\label{app:CC_ueg}
 
\subsection{Comparison with CCSDT and CCSDTQ correlation energy at small $N$}

In \cref{tab:app_ecc_N14,tab:app_ecc_N54} we show the $E_c$ calculated with CCSD(T), CCSD(2), CCSDnm(2), and CCSD(cT) at small $N$ where direct comparison to full CCSDT and CCSDTQ can be made. First, CCSD(T) overestimates $E_c$ relative to CCSDT even at these small $N$. CCSD(cT) and CCSDnm(2) are generally closer to CCSDT (and CCSDTQ at $N=14$) than CCSD(2) due to the effect of renormalized orbital energies. Interestingly, CCSDnm(2) gives larger $E_c$ than CCSD(cT) at higher densities, but the order flips over at lower densities.

\begin{table}[H]
\caption{$E_c$ per electron (mHa) in the CBS limit of the $N=14$ UEG with a $\Gamma$-centered cell. CBS limits for all methods other than CCSDTQ are obtained by linear $1/M$ fits over $M=389$, 515 and 739. CCSDTQ is the CCSDT CBS limit plus the increment $E_{\mathrm{CCSDTQ}}-E_{\mathrm{CCSDT}}$ at $M=93$. We also compare the results obtained in this work with CC (second block) and QMC (third block) results in the literature.}
\label{tab:app_ecc_N14}
\begin{ruledtabular}
\begin{tabular}{lccccc}
Method & $r_s=1$ & $r_s=2$ & $r_s=3$ & $r_s=4$ & $r_s=5$\\
\hline
CCSD & $-36.75$ & $-29.24$ & $-24.27$ & $-20.74$ & $-18.12$\\
CCSD(T) & $-37.91$ & $-31.51$ & $-27.15$ & $-23.92$ & $-21.42$\\
CCSD(2) & $-37.86$ & $-31.25$ & $-26.66$ & $-23.25$ & $-20.61$\\
CCSD(cT) & $-37.85$ & $-31.33$ & $-26.88$ & $-23.61$ & $-21.08$\\
CCSDnm(2) & $-37.89$ & $-31.39$ & $-26.90$ & $-23.58$ & $-21.00$\\
CCSDT & $-37.90$ & $-31.45$ & $-27.00$ & $-23.69$ & $-21.11$\\
CCSDTQ & $-37.94$ & $-31.63$ & $-27.35$ & $-24.18$ & $-21.71$\\
\hline
CCSD (Ref.~\citenum{Neufeld2023}) & $-36.7$ & $-29.2$ & -- & -- & $-18.1$\\
CCSDT (Ref.~\citenum{Neufeld2023}) & $-37.8$ & $-31.4$ & -- & -- & $-21.1$\\
CCSD (Ref.~\citenum{Masios2023}) & $-36.7$ & $-29.2$ & $-24.2$ & -- & $-18.1$\\
CCSD(T) (Ref.~\citenum{Masios2023}) & $-37.9$ & $-31.5$ & $-27.1$ & -- & $-21.4$\\
CCSD(cT) (Ref.~\citenum{Masios2023}) & $-37.8$ & $-31.3$ & $-26.9$ & -- & $-21.1$\\
CCSD (Ref.~\citenum{Neufeld2017}) & $-36.8$ & $-29.3$ & $-24.3$ & -- & $-18.1$\\
CCSDT (Ref.~\citenum{Neufeld2017}) & $-37.9$ & $-31.5$ & $-27.0$ & -- & $-21.2$\\
CCSDTQ (Ref.~\citenum{Neufeld2017}) & $-37.9$ & $-31.7$ & $-27.4$ & -- & $-21.5$\\
CCSDTQ5 (Ref.~\citenum{Neufeld2017}) & $-37.9$ & $-31.7$ & $-27.4$ & -- & $-21.6$\\
\hline
i-FCIQMC (Ref.~\citenum{PhysRevB.86.035111}) & $-38.0$ & $-31.8$ & -- & -- & $-21.9$\\
ph-AFQMC (Ref.~\citenum{Lee2019}) & $-37.8$ & $-31.6$ & $-26.6$ & -- & -- \\
DMC (Ref.~\citenum{Cassella2023}) & $-37.5$ & $-31.3$ & -- & -- & $-21.8$ \\
\end{tabular}
\end{ruledtabular}
\end{table}

\begin{table}[H]
\caption{$E_c$ per electron (mHa) in the CBS limit for the $N=54$ UEG with $\Gamma$-centered cell. CBS limits for all methods other than CCSDT are obtained by linear $1/M$ fits over $739 \le M \le 1365$. CCSDT is the CCSD CBS limit plus the increment $E_{\mathrm{CCSDT}}-E_{\mathrm{CCSD}}$ extrapolated from $M=341, 485,739$. A comparison of the results obtained in this work and CC (second block) and QMC (third block) results in the literature is also shown.}
\label{tab:app_ecc_N54}
\begin{ruledtabular}
\begin{tabular}{lccccc}
Method & $r_s=1$ & $r_s=2$ & $r_s=3$ & $r_s=4$ & $r_s=5$\\
\hline
CCSD & $-38.51$ & $-30.34$ & $-25.04$ & $-21.33$ & $-18.58$\\
CCSD(T) & $-40.05$ & $-33.26$ & $-28.68$ & $-25.30$ & $-22.68$\\
CCSD(2) & $-39.94$ & $-32.84$ & $-27.97$ & $-24.37$ & $-21.60$\\
CCSD(cT) & $-39.93$ & $-32.94$ & $-28.23$ & $-24.79$ & $-22.13$\\
CCSDnm(2) & $-39.99$ & $-33.03$ & $-28.30$ & $-24.82$ & $-22.12$\\
CCSDT & $-40.01$ & $-33.09$ & $-28.36$ & $-24.85$ & $-22.12$\\
\hline
CCSD (Ref.~\citenum{Neufeld2023}) & $-38.4$ & $-30.2$ & -- & -- & $-18.5$\\
CCSDT (Ref.~\citenum{Neufeld2023}) & $-39.8$ & $-32.9$ & -- & -- & $-21.9$\\
CCSD (Ref.~\citenum{Masios2023}) & $-38.4$ & $-30.2$ & -- & -- & $-18.5$\\
CCSD(T) (Ref.~\citenum{Masios2023}) & $-39.9$ & $-33.1$ & -- & -- & $-22.6$\\
CCSD(cT) (Ref.~\citenum{Masios2023}) & $-39.8$ & $-32.8$ & -- & -- & $-22.1$\\
\hline
FCIQMC (Ref.~\citenum{Shepherd2012QMC}) & $-39.2$ & -- & -- & -- & --\\
ph-AFQMC (Ref.~\citenum{Lee2019}) & $-39.6$ & $-33.1$ & -- & -- & $-19.6$ \\
DMC (Ref.~\citenum{LopezRos2006}) & $-39.4$ & $-31.9$ & -- & -- & $-22.7$ \\
\end{tabular}
\end{ruledtabular}
\end{table}

\subsection{CC results for the 2D UEG}

We extend the investigation for the 3D UEG to the 2D UEG using closed-shell cells with $N$ electrons in a square cell centered at the $\Gamma$ point, with $N=$26, 50, 90, 162, 226, 338, 442, 554, 730, and 882. For CCSD, CBS extrapolation is done via the same $1/M$ form over $\chi^2=16$, 20 and 24, and we add the correction of $E^{\mathrm{CBS}}(\chi^2=32,40,48)-E^{\mathrm{CBS}}(\chi^2=16,20,24)$ at $N=90$. The TDL is obtained from the
size correction of Ref.~\citenum{Attaccalite2002}, 
\begin{equation}
E_{\mathrm{CCSD}}(N)=E_{\mathrm{CCSD}}^{\infty}+d\,(t_N-t_\infty)-\eta/N ,
\label{eq:attaccalite}
\end{equation}
fit over $N=26$--$882$. Here $t_N$ is the kinetic energy per electron of the non-interacting gas of $N$ electrons, and 
$t_\infty=1/2r_s^2$ is its value in the TDL. We note the finite-size effect for CCSD in 2D UEG is smaller than in the 3D UEG. For the triples correction methods we again extrapolate the difference with CCSD with a $1/M$ form over $\chi^2=4$, 6 and add $E^{\mathrm{CBS}}(\chi^2=8,10,12) - E^{\mathrm{CBS}}(\chi^2=4,6)$ evaluated at $N=442$. To get to the TDL we extrapolate the difference with CCSD using an $N^{-5/4}$ form with the four largest $N$. Unlike the 3D case, CCSD(T) also converges for the 2D UEG in the TDL. 

In \cref{tab:app_ecc_2d}, we see the conclusions are generally the same as for the 3D UEG: the triple-level corrections bridge much of the gap between CCSD and DMC. CCSD(2) yields lower $E_c$ compared to CCSDnm(2), and CCSDnm(2) is still more correlated than CCSD(cT) at high densities and less correlated at low densities. Although CCSD(T) does not diverge for the 2D UEG, it consistently overshoots the correlation energy compared to DMC for all metallic densities. 

\begin{table}[H]
\caption{TDL/CBS correlation energies per electron (mHa) of the 2D UEG. DMC from
Ref.~\citenum{Attaccalite2002}.}
\label{tab:app_ecc_2d}
\begin{ruledtabular}
\begin{tabular}{lccccc}
Method & $r_s=1$ & $r_s=2$ & $r_s=3$ & $r_s=4$ & $r_s=5$\\
\hline
CCSD       & $-100.45$ & $-70.88$ & $-54.97$ & $-44.96$ & $-38.07$\\
CCSD(T)    & $-112.23$ & $-85.06$ & $-69.05$ & $-58.32$ & $-50.59$\\
CCSD(2)    & $-109.50$ & $-80.38$ & $-63.64$ & $-52.72$ & $-45.03$\\
CCSD(cT)   & $-111.12$ & $-83.83$ & $-67.92$ & $-57.33$ & $-49.71$\\
CCSDnm(2) & $-111.37$ & $-83.46$ & $-67.13$ & $-56.30$ & $-48.55$\\
\hline
DMC        & $-110.55$ & $-83.31$ & $-67.49$ & $-56.98$ & $-49.44$\\
\end{tabular}
\end{ruledtabular}
\end{table}

\section{Details for \textit{ab initio} calculations}\label{app:abinitio}

\textit{Ab initio} calculations were done using the periodic extension of Q-Chem, QC-PBC.\cite{QCHEM7} Here we first lay out the implementation details of the methods introduced in this work in QC-PBC, then describe the details of the relevant computational settings used for the numbers reported in \cref{tab:li_eos,tab:na_eos,tab:diamond_eos}.

\subsection{Implementation details for dRPA calculations}
The dRPA correlation energy is implemented with the direct ring coupled cluster doubles (drCCD) formulation.\cite{Scuseria2008} 
The amplitude equation to solve in drCCD takes the form of a Riccati equation:
\begin{align}\label{eq:drCCD}
    \mathbf{T} = -\boldsymbol{\Delta}\hspace{2pt}\circ\hspace{2pt}\left(\mathbf{B}^* + \mathbf{A}^*\mathbf{T} + \mathbf{TA} + \mathbf{TBT}  \right) 
\end{align}
and the drCCD correlation energy is evaluated as 
\begin{align}
    E_{\mathrm{drCCD}} &= \frac{1}{2} \text{Tr}(\mathbf{B}\mathbf{T})
\end{align}
where elements of $\Delta$, $\mathbf{A}$, and $\mathbf{B}$ are respectively:
\begin{align}
    \Delta_{ia,jb} &= 1/ (\varepsilon_a + \varepsilon_b - \varepsilon_i - \varepsilon_j)\\
    \mathbf{A}_{ia, jb} &= (ia|bj) \quad;\quad
    \mathbf{B}_{ia, jb} = (ia|jb)
\end{align}

The amplitude equation written in the form of \cref{eq:drCCD} is evaluated at $\mathcal{O}(N^6)$ cost, where $N$ is the size of the system.\cite{Scuseria2008} However, using a low-rank approximation of the electron-repulsion integrals (ERIs) such as resolution-of-identity (RI) or Cholesky decomposition (CD), one can reduce this evaluation cost to $\mathcal{O}(N^4)$. In the case of real ERIs, due to permutational symmetry, $\mathbf{A}$ and $\mathbf{B}$ are identical, and the $\mathcal{O}(N^4)$ algorithm has been demonstrated in Refs.~\citenum{Hesselmann_RandomphaseapproximationCorrelationMethod2012, Kallay_LinearscalingImplementationDirect2015}, where \cref{eq:drCCD} can be rewritten as:
\begin{align}\label{eq:fac_amp}
    \mathbf{T} = - \sum_{\omega} \mathbf{e}_\omega \cdot (\mathbf{L} + \mathbf{T}\mathbf{L})(\mathbf{L} + \mathbf{T}\mathbf{L})^T \cdot \mathbf{e}_\omega^T
\end{align}
where $\mathbf{L}$ is the low-rank decomposed form (either RI or Cholesky vector) of the ERI, $\mathbf{B} = \mathbf{L}\mathbf{L}^T$, and $\mathbf{e}_\omega$ is also obtained from the Cholesky decomposition of $\Delta$:
\begin{equation}
    \Delta = \sum_\omega \mathbf{e}_\omega \mathbf{e}_\omega^T    
\end{equation}
\cref{eq:fac_amp} can be written as an update equation of the three-index matrix $\mathbf{U} = \mathbf{L} + \mathbf{T}\mathbf{L}$, such that the storage cost can be reduced to $\mathcal{O}(N^3)$ instead of the original $\mathcal{O}(N^4)$ cost of storing $\mathbf{T}$.

However, for periodic systems, additional considerations must be taken into account. The drCCD correlation energy can be written as a sum over contributions from each momentum $\qq$, and for each $\qq$ the Riccati equation is written as:
\begin{equation}
    \mathbf{T}_q = -\boldsymbol{\Delta}\hspace{2pt}\circ\hspace{2pt}\left(\mathbf{B}_{q}^{*} + \mathbf{A}_{q}^*\mathbf{T}_{q} + \mathbf{T}_{q}\mathbf{A}_{-q} + \mathbf{T}_{q}\mathbf{B}_{-q}\mathbf{T}_{q}  \right), \label{eq:Tq_update}
\end{equation}
where elements of $\mathbf{A}$ and $\mathbf{B}$ are 
\begin{align}\label{eq:eri_periodic}
    \mathbf{A}_{ia, jb} &= (i_{\mathbf{k}_i}a_{\mathbf{k}_a}|b_{\mathbf{k}_b}j_{\mathbf{k}_j}) = (i_{\mathbf{k}_i}a_{\mathbf{k}_i + \mathbf{q}}|b_{\mathbf{k}_j + \mathbf{q}}j_{\mathbf{k}_j}) \\
    \mathbf{B}_{ia, jb} &= (i_{\mathbf{k}_i}a_{\mathbf{k}_a}|j_{\mathbf{k}_j}b_{\mathbf{k}_b}) = (i_{\mathbf{k}_i}a_{\mathbf{k}_i + \mathbf{q}}|j_{\mathbf{k}_j}b_{\mathbf{k}_j - \mathbf{q}})
\end{align}
and the $*$ superscript denotes complex conjugation. The excitation from the occupied orbital to the virtual orbital corresponds to a momentum transfer of $\qq$ on the bra side and $-\qq$ on the ket side. Thus, permutational symmetry is broken, and $\mathbf{A}$ and $\mathbf{B}$ are not equivalent; in addition, the energy denominator $\Delta^{\qq,-\qq}$ is also no longer symmetric and positive semi-definite, so one cannot directly Cholesky decompose it.

To retain the $\mathcal{O}(N^4)$ computation cost and $\mathcal{O}(N^3)$ memory cost, we extend the algorithm using Ref.~\citenum{Hesselmann_RandomphaseapproximationCorrelationMethod2012} to address these challenges. We write the RI factorized integrals at each $\qq$ as:
\begin{align}
  \mathbf{L}_{ia,P} &= \frac{1}{\sqrt{N_k}}\,(i_{\kk}\,a_{\kk+\qq}|P)_\qq \\
  \mathbf{R}_{jb,P} &= \frac{1}{\sqrt{N_k}}\,(j_{\kk+\qq}\,b_{\kk}|P)_{-\qq} ,
\end{align}
where $P$ is the auxiliary function index with dimension $N_{\mathrm{aux}}$, $(pq|rs)=\sum_P (pq|P)_{\qq}\,(rs|P)_{-\qq}$, and $(qp|P)_{-\qq}=(pq|P)_{\qq}^*$. 
\cref{eq:eri_periodic} is then written as:
\begin{align}
  \mathbf{B}_\qq &= \mathbf{L}\mathbf{R}^T, \qquad \mathbf{B}_{-\qq} = \mathbf{R}\mathbf{L}^T \\
  \qquad \mathbf{A}_\qq &= \mathbf{L}\mathbf{L}^\dagger, \qquad
  \mathbf{A}_{-\qq} = \mathbf{R}\mathbf{R}^\dagger.
\end{align}
Efficient decomposition of the energy denominator $\Delta^{\qq,-\qq}$ can be done by embedding it into a symmetric supermatrix:
\begin{equation}
  \bar{\boldsymbol\Delta}=
  \begin{pmatrix}
    \Delta^{\qq\qq} & \Delta^{\qq,-\qq}\\
    {\Delta^{\qq,-\qq}}^{T} & \Delta^{-\qq,-\qq}
  \end{pmatrix},
\end{equation}
which can then be Cholesky decomposed as $\bar{\boldsymbol\Delta}\approx\sum_\omega\bar{\mathbf e}_\omega\bar{\mathbf e}_\omega^T$, where $\bar{\mathbf e}_\omega = \{\mathbf e_\omega^{\qq},\mathbf e_\omega^{-\qq}\}$, and $\Delta^{\qq,-\qq} = \sum_\omega^{N_{\mathrm{Chol}}}\mathbf e_\omega^{\qq}\,\big(\mathbf e_\omega^{-\qq}\big)^T$.
With both factorizations, we can then write \cref{eq:Tq_update} as:
\begin{align}
    \mathbf T_\qq&=-\sum_\omega(\mathbf e_\omega^{\qq}\cdot\mathbf U)(\mathbf e_\omega^{-\qq}\cdot\mathbf V)^T \label{eq:Tq_UV}\\
    \mathbf U &= \mathbf L^* + \mathbf T_\qq\mathbf R, \quad
    \mathbf V = \mathbf R^* + \mathbf T_\qq^T\mathbf L
\end{align}
During each iteration of the amplitude equation, one updates the three index matrices $\mathbf{U}$ and $\mathbf{V}$ by:
\begin{align}
  \mathbf U&\leftarrow\mathbf L^*-\sum_\omega(\mathbf e_\omega^{\qq}\cdot\mathbf U)\,\mathbf X_\omega\\
  \mathbf V&\leftarrow\mathbf R^*-\sum_\omega(\mathbf e_\omega^{-\qq}\cdot\mathbf V)\,\mathbf Y_\omega^T,
\end{align}
where $\mathbf X_\omega=(\mathbf e_\omega^{-\qq}\cdot\mathbf V)^T\mathbf R$ and
$\mathbf Y_\omega=\mathbf L^T(\mathbf e_\omega^{\qq}\cdot\mathbf U)$.
The final drCCD (dRPA) correlation energy per $\qq$ is obtained as: 
\begin{align}
 E_\qq^{\mathrm{drCCD}} = \frac12\mathrm{Tr}(\mathbf T_\qq\mathbf B_{-\qq})=-\frac12\sum_\omega\mathrm{Tr}(\mathbf Y_\omega\mathbf X_\omega)   
\end{align}
which can also be evaluated at $\mathcal{O}(N^4)$ computation cost, since the intermediates $\mathbf X_\omega$ and $\mathbf Y_\omega$ are of size $N_{\mathrm{aux}}\times N_{\mathrm{aux}}$. The SOSEX contribution to the total correlation energy is written as:
\begin{equation}
  E_\mathrm{c}^{\mathrm{SOSEX}} = -\frac{1}{2N_k}\sum_\qq\sum_{ia,jb}(\mathbf T_\qq)_{ia,jb}\,(\mathbf B_{\qq^\prime})_{ib,ja}
  \label{eq:ESOSEX}
\end{equation}
where $\qq^\prime = (\kk_j-\qq) - \kk_i$. At each $\qq$ the amplitude $\mathbf{T}_\qq$ is rebuilt from the stored three index objects $\mathbf{U}_\qq$ and $\mathbf{V}_\qq$ via \cref{eq:Tq_UV}, then \cref{eq:ESOSEX} can be evaluated at $\mathcal{O}(N^5)$ cost using the RI factorization of $\mathbf{B}$ at $\qq^\prime$. For dRPA[3], only the final evaluation of third-order diagrams scales as $\mathcal{O}(N^6)$, as shown in \cref{tab:cost}. This makes dRPA[3] scale as iterative $\mathcal{O}(N_k^2N^4)$ plus one shot $\mathcal{O}(N_k^4N^6)$ in compute and $\mathcal{O}(N_k^2N^3)$ in storage, instead of the iterative $\mathcal{O}(N_k^4N^6)$ compute cost and $\mathcal{O}(N_k^3N^4)$ storage cost of CCSD.

\begin{table}[H]
\caption{Computational cost of each step of 
dRPA[3]. $N_k$ denotes number of $k$-points,  $N_{\mathrm{occ}}$ and
$N_{\mathrm{vir}}$ are the numbers of occupied and virtual orbitals, and $N_{\mathrm{aux}}$ is the dimension of the
auxiliary basis. The first two steps are iterative while the final SOSEX and third-order energy evaluation steps are one-shot.}
\label{tab:cost}
\begin{ruledtabular}
\begin{tabular}{ll}
Step & Cost\\
\hline
Amplitude equation & $\order(N_k^2N_{\mathrm{occ}}N_{\mathrm{vir}}N_{\mathrm{aux}}^2)$ \\
$E^{\mathrm{dRPA}}$ & $\order(N_k^2N_{\mathrm{occ}}N_{\mathrm{vir}}N_{\mathrm{aux}}^2)$ \\
$E^{\mathrm{SOSEX}}$ & $\order(N_k^3N_{\mathrm{occ}}^2N_{\mathrm{vir}}^2N_{\mathrm{aux}})$ \\
$E_{pp}$ & $\order(N_k^4N_{\mathrm{occ}}^2N_{\mathrm{vir}}^4)$ \\
$E_{hh}$ & $\order(N_k^4N_{\mathrm{occ}}^4N_{\mathrm{vir}}^2)$ \\
$E_{ph}$ & $\order(N_k^4N_{\mathrm{occ}}^3N_{\mathrm{vir}}^3)$ \\
\end{tabular}
\end{ruledtabular}
\end{table}

\subsection{Computational details}

All calculations used the all-electron cc-pVXZ basis sets\cite{Dunning1989, Prascher2010} and the autoaux procedure\cite{Stoychev2017} to generate the auxiliary basis set for HF calculations, which were carried out using RI-J and tensor hypercontraction (THC)-K algorithms developed recently in our group.\cite{Dinh2026, dinh2026fastallelectronperiodicexact} For correlation energy calculations we used the RIMP2-cc-pVXZ auxiliary basis set\cite{Weigend2002, Httig2005} with frozen core orbitals. The Madelung correction\cite{fraser_finite-size_1996} was included in the orbital energies for correlation energy calculations. For implementing k-points CC methods in QC-PBC, we used SeQuant\cite{Gaudel2026SeQuant} to derive Wick contractions and implemented the CC equations using TiledArray\cite{TiledArray, Harrison2016MADNESS, Calvin2015}, and further optimized for performance via hybrid MPI-OpenMP parallelization strategies.

For each system, the cohesive energy was evaluated at seven lattice constants around the equilibrium and fitted using the Birch-Murnaghan equation of state\cite{birch_finite_1947, murnaghan_compressibility_1944} to obtain the equilibrium cohesive energy $E_0$ (eV), equilibrium lattice constant $a_0$ (\AA), and bulk modulus $B_0$ (GPa). We applied a counterpoise correction to all cohesive energy calculations.\cite{boys_calculation_1970} At every lattice constant $a$, both the HF and the correlation energies were extrapolated to the TDL using the cc-pVDZ basis set, plus a basis-set correction evaluated on a smaller $k$-mesh. For HF,
\begin{equation}
  E_\mathrm{HF}(a) = E_\mathrm{HF}^{\mathrm{DZ,TDL}}(a)
  + \big[E_\mathrm{HF}^{\mathrm{CBS}} - E_\mathrm{HF}^{\mathrm{DZ}}\big](a),
  \label{eq:hf_composite}
\end{equation}
where the CBS value is obtained by extrapolating HF energies using the two-point exponential form $E_X = E_\mathrm{CBS} + A e^{-\alpha X}$ over TZ and QZ.\cite{halkier_basis-set_1999} 
For the correlation energy, due to the higher computational cost of extrapolating each point on the EOS curve to the TDL, we use a composite correction scheme:
\begin{equation}
  E_\mathrm{c}(a) = E_\mathrm{c}^{\mathrm{DZ},n^3}(a)
  + \big[E_\mathrm{c}^{\mathrm{CBS}} - E_\mathrm{c}^{\mathrm{DZ}}\big]_{3^3}(a)
  + \Delta E_\mathrm{c}^{\mathrm{TDL}}(a^*) ,
  \label{eq:corr_composite}
\end{equation}
where $E_\mathrm{c}^{\mathrm{CBS}}$ is obtained via the two-point $X^{-3}$ extrapolation over TZ and QZ,\cite{Helgaker1997} and $\Delta E_\mathrm{c}^{\mathrm{TDL}}$ is the difference between the TDL-extrapolated DZ correlation energy and its value on the largest mesh $n^3$, evaluated at $a^*$, the point on the EOS closest to the equilibrium lattice constant. 

\newpage
\subsubsection{Lithium} 
\begin{figure}[H]
    \centering
    \includegraphics[width=0.65\linewidth]{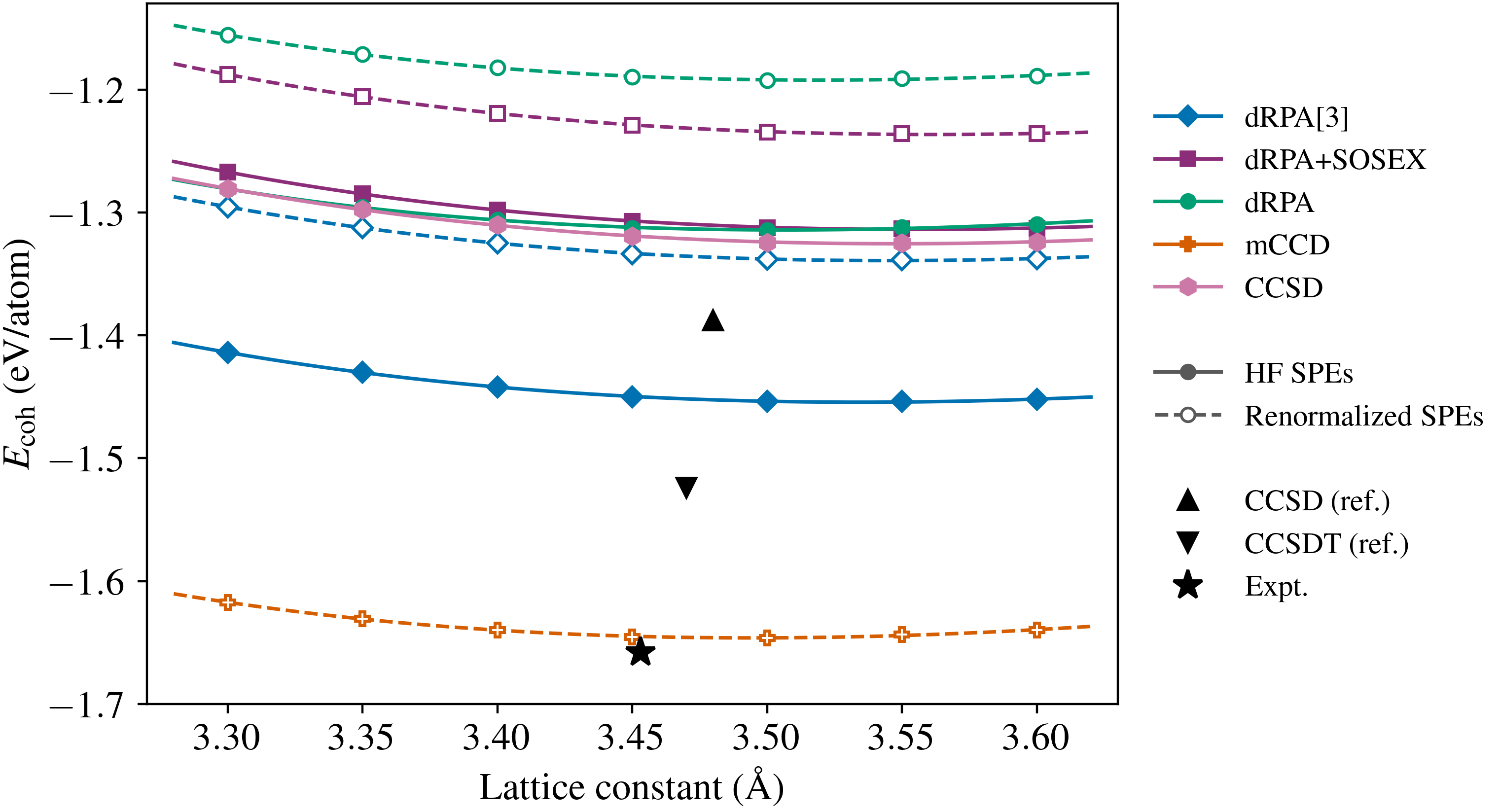}
    \caption{Cohesive energy of BCC Li at lattice constants near equilibrium geometry calculated with different methods. Filled markers are used for HF SPEs, and open-faced markers for renormalized SPEs. The solid and dashed lines represent the  Birch-Murnaghan equation-of-state fit. }
    \label{fig:app_li_eos}
\end{figure}

Crystalline Li calculations were done using the two-atom body-centered cubic (BCC) unit cell, using a Monkhorst--Pack grid shifted by $(\tfrac14,\tfrac14,\tfrac14)$ to include the Baldereschi point\cite{baldereschi_meanvalue_1973} for sampling the Brillouin zone. The HF energy was extrapolated to the TDL by a linear fit in $N_k^{-2/3}$ over $N_k = 7^3 - 10^3$, and the CBS correction in \cref{eq:hf_composite} was evaluated at $N_k = 7^3$. For mCCD and the dRPA family of methods, $n = 6$ in \cref{eq:corr_composite}, and $\Delta E_\mathrm{c}^{\mathrm{TDL}}$ was obtained from a $bN_k^{-2/3} + cN_k^{-1}$ fit\cite{Neufeld2023} over $N_k = 4^3$--$6^3$. For CCSD, $n = 5$ and $\Delta E_\mathrm{c}^{\mathrm{TDL}}$ was obtained from an $bN_k^{-2/3}$ fit over $N_k = 4^3$--$5^3$.
Equilibrium properties calculated from each method are shown in \cref{tab:li_eos}, and the equation-of-state curve is shown in \cref{fig:app_li_eos}. The difference between the CCSD numbers reported in this work and those reported in Refs.~\citenum{Neufeld2022, Neufeld2023} is likely due to different treatments of pseudopotentials, basis sets, and the TDL extrapolation scheme. 

\begin{table}[H]
\caption{Cohesive energy $E_0$ (eV/atom), equilibrium lattice constant $a_0$ (\AA), and bulk modulus $B_0$ (GPa) of BCC Li calculated from different methods. Previously reported CCSD and CCSDT values from Ref.~\citenum{Neufeld2023} are also shown. Experimental result with ZPE correction from Ref.~\citenum{Schimka2011}.}
\label{tab:li_eos}
\begin{ruledtabular}
\begin{tabular}{lcccc}
Method & Renormalization & $E_0$ & $a_0$ & $B_0$ \\
\hline
HF                                      & --     & $-0.60$ & 3.68 &  9.7 \\
\dottedrule
mCCD                                   & \cmark & $-1.65$ & 3.49 & 13.3 \\
\dottedrule
\multirow{2}{*}{dRPA}                   & \xmark & $-1.31$ & 3.51 & 13.0 \\
                                        & \cmark & $-1.19$ & 3.52 & 12.6 \\
\dottedrule
\multirow{2}{*}{dRPA+SOSEX}             & \xmark & $-1.31$ & 3.55 & 11.7 \\
                                        & \cmark & $-1.24$ & 3.56 & 11.6 \\
\dottedrule
\multirow{2}{*}{dRPA[3]}        & \xmark & $-1.45$ & 3.53 & 12.4 \\
                                        & \cmark & $-1.34$ & 3.55 & 12.1 \\
\dottedrule
CCSD                                    & --     & $-1.33$ & 3.55 & 12.5 \\
\dottedrule
CCSD\cite{Neufeld2023}                 & --     & $-1.39$ & 3.48 & 12.9 \\
\dottedrule
CCSDT\cite{Neufeld2023}                & --     & $-1.52$ & 3.47 & 13.2 \\
\dottedrule
Expt. (ZPE corrected)                   & --     & $-1.66$ & 3.45 & 13.9 \\
\end{tabular}
\end{ruledtabular}
\end{table}

\newpage
\subsubsection{Sodium} 
\begin{figure}[H]
    \centering
    \includegraphics[width=0.65\linewidth]{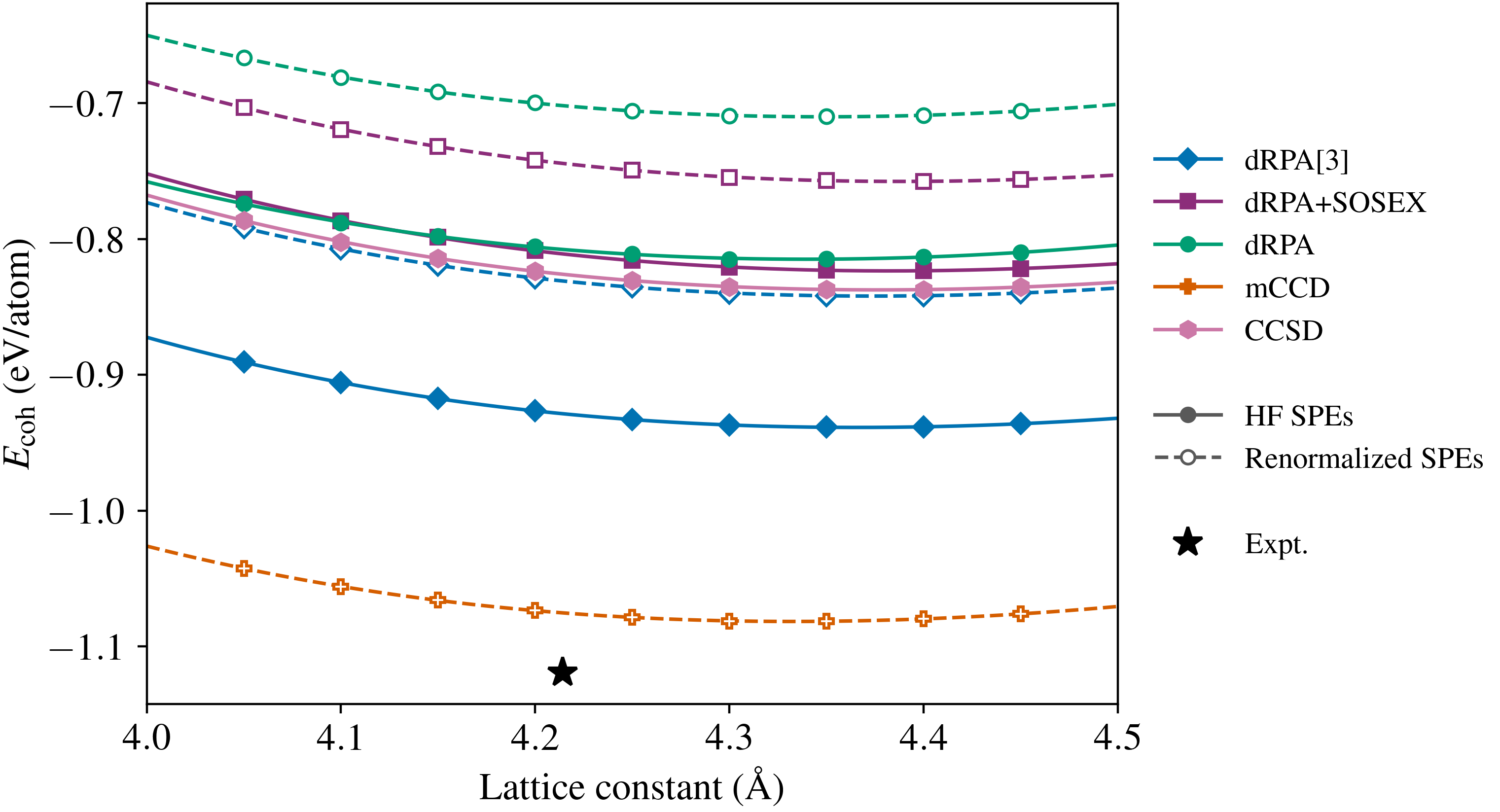}
    \caption{Cohesive energy of BCC Na at lattice constants near the equilibrium geometry calculated with different methods. Filled markers are used for HF SPEs, and open-faced markers for renormalized SPEs. The solid and dashed lines represent the  Birch-Murnaghan equation-of-state fit. }
    \label{fig:app_na_eos}
\end{figure}

Crystalline Na calculations were done using the two-atom body-centered cubic (BCC) unit cell. For smoother convergence toward the TDL, we used $4^3$ offsets of the mesh spacing at each k-point mesh to obtain twist-averaged HF energies.\cite{Lin2001} The HF energy was then extrapolated to the TDL by a linear fit in $N_k^{-2/3}$ over $N_k = 6^3 - 9^3$, and the CBS correction in \cref{eq:hf_composite} was evaluated at $N_k = 6^3$. For correlation energy calculations, we use a Baldereschi-shifted mesh and the same TDL/CBS correction settings as Li. Equilibrium properties calculated from each method are shown in \cref{tab:na_eos}, and the equation-of-state curve is shown in \cref{fig:app_na_eos}. 

\begin{table}[H]
\caption{Cohesive energy $E_0$ (eV/atom), equilibrium lattice constant $a_0$ (\AA), and bulk modulus $B_0$ (GPa) of BCC Na calculated from different methods. Experimental result with ZPE correction from Ref.~\citenum{Schimka2011}.}
\label{tab:na_eos}
\begin{ruledtabular}
\begin{tabular}{lcccc}
Method & Renormalization & $E_0$ & $a_0$ & $B_0$ \\
\hline
HF                                      & --     & $-0.23$ & 4.51 & 5.1 \\
\dottedrule
mCCD                                   & \cmark & $-1.08$ & 4.33 & 7.0 \\
\dottedrule
\multirow{2}{*}{dRPA}                   & \xmark & $-0.81$ & 4.34 & 7.2 \\
                                        & \cmark & $-0.71$ & 4.35 & 7.0 \\
\dottedrule
\multirow{2}{*}{dRPA+SOSEX}             & \xmark & $-0.82$ & 4.38 & 6.5 \\
                                        & \cmark & $-0.76$ & 4.39 & 6.4 \\
\dottedrule
\multirow{2}{*}{dRPA[3]}        & \xmark & $-0.94$ & 4.37 & 6.6 \\
                                        & \cmark & $-0.84$ & 4.37 & 6.5 \\
\dottedrule
CCSD                                    & --     & $-0.84$ & 4.38 & 6.5 \\
\dottedrule
Expt. (ZPE corrected)                   & --     & $-1.12$ & 4.21 & 7.7 \\
\end{tabular}
\end{ruledtabular}
\end{table}

\newpage
\subsubsection{Diamond}
Diamond calculations used the two-atom face-centered cubic (FCC) primitive cell, with $\Gamma$-centered Monkhorst--Pack grids. Since diamond has a finite band gap, an $N_k^{-1}$ fit form was used for all TDL extrapolations.  $E_\mathrm{HF}^{\mathrm{DZ,TDL}}$ was obtained from $N_k = 7^3$ and $8^3$, and the CBS correction in \cref{eq:hf_composite} was evaluated at $N_k = 7^3$. For mCCD and the dRPA family of methods, $n = 5$, and $\Delta E_\mathrm{c}^{\mathrm{TDL}}$ was obtained from $N_k = 4^3$ and $5^3$. For CCSD, $n = 4$, and $\Delta E_\mathrm{c}^{\mathrm{TDL}}$ was obtained from $N_k = 3^3$ and $4^3$. Our CCSD energy agrees quite well with that reported in Ref.~\citenum{Li2026}, which also uses all-electron basis sets and no pseudopotential. We also note that the LNO-CCSD(T) cohesive energy from Ref.~\citenum{ye_periodic_2024} is likely to be overestimated since it includes finite-size and basis-set corrections evaluated at the MP2 level, which overestimates the binding in semiconductors.

\begin{table}[H]
\caption{Cohesive energy $E_0$ (eV/atom), equilibrium lattice constant $a_0$ (\AA), and bulk modulus $B_0$ (GPa) of diamond calculated from different methods. mCCD with HF SPEs is MP2. Previously reported CCSD value from Ref.~\citenum{Li2026} and LNO-CCSD(T) value from Ref.~\citenum{ye_periodic_2024} are also shown. Experimental result with ZPE correction from Ref.~\citenum{Schimka2011}.}
\label{tab:diamond_eos}
\begin{ruledtabular}
\begin{tabular}{lcccc}
Method & Renormalization & $E_0$ & $a_0$ & $B_0$ \\
\hline
HF                                      & --     & $-5.28$ & 3.55 & 497 \\
\dottedrule
\multirow{2}{*}{mCCD}                  & \xmark & $-8.01$ & 3.55 & 450 \\
                                        & \cmark & $-7.76$ & 3.54 & 469 \\
\dottedrule
\multirow{2}{*}{dRPA}                   & \xmark & $-7.10$ & 3.54 & 470 \\
                                        & \cmark & $-6.99$ & 3.53 & 480 \\
\dottedrule
\multirow{2}{*}{dRPA+SOSEX}             & \xmark & $-7.13$ & 3.53 & 487 \\
                                        & \cmark & $-7.05$ & 3.53 & 491 \\
\dottedrule
\multirow{2}{*}{dRPA[3]}        & \xmark & $-7.49$ & 3.54 & 471 \\
                                        & \cmark & $-7.37$ & 3.54 & 479 \\
\dottedrule
CCSD                                    & --     & $-7.27$ & 3.55 & 461 \\
\dottedrule
CCSD\cite{Li2026}                      & --     & $-7.26$ & --   & --  \\
\dottedrule
LNO-CCSD(T)\cite{ye_periodic_2024}     & --     & $-7.64$ & 3.56 & 448 \\
\dottedrule
Expt. (ZPE corrected)                   & --     & $-7.55$ & 3.55 & 455 \\
\end{tabular}
\end{ruledtabular}
\end{table}

\begin{figure}[H]
    \centering
    \includegraphics[width=0.65\linewidth]{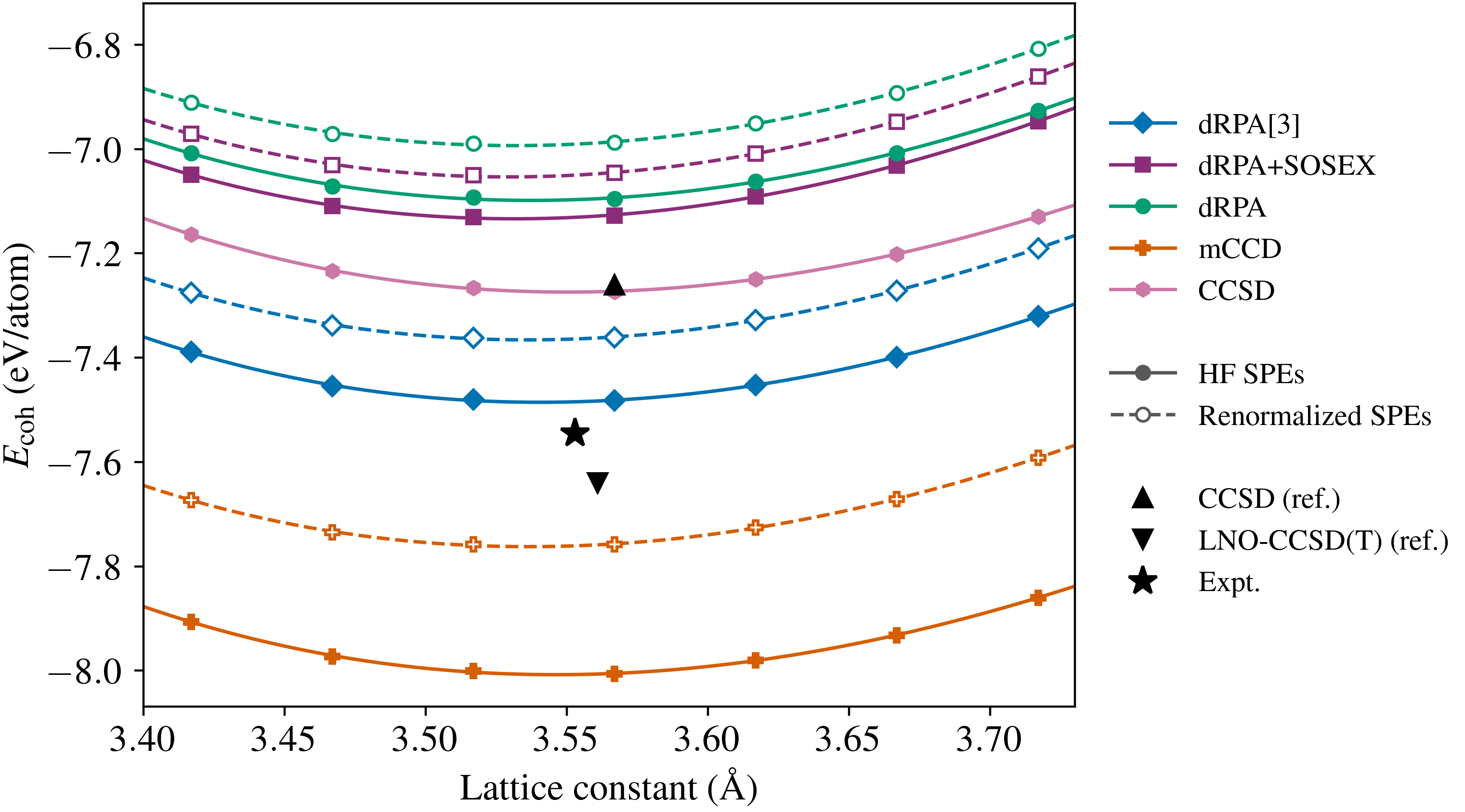}
    \caption{Cohesive energy of diamond at lattice constants near the equilibrium geometry calculated with different methods. Filled markers are used for HF SPEs, and open-faced markers for renormalized SPEs. The solid and dashed lines represent the  Birch-Murnaghan equation-of-state fit. }
    \label{fig:app_diamond_eos}
\end{figure}

\section{Molecular benchmarks}\label{app:w411}

\begin{figure}[H]
    \centering
    \includegraphics[width=\linewidth]{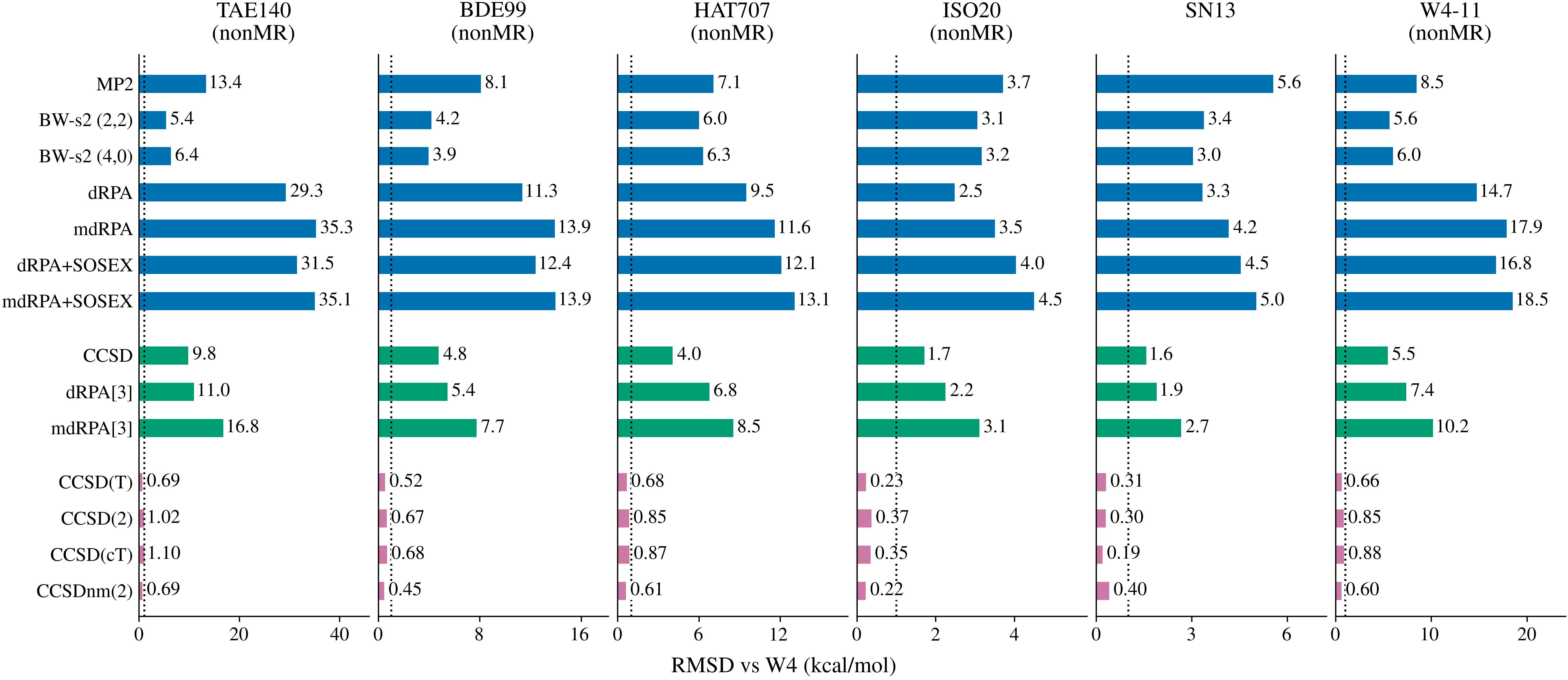}
    \caption{Root-mean-square deviation (RMSD) for each subset of the W4-11 data set, including only non-multireference (non-MR) data points. The black dotted lines indicate chemical accuracy of 1 kcal/mol. BW-s2(2,2) here is identical to mCCD in the main text.}
    \label{fig:app_w411_rmsd}
\end{figure}
We benchmark the performance of the various wavefunction-based correlation methods studied in this work on molecular systems, using the W4-11 thermochemistry benchmark set.\cite{Karton2011} The W4-11 dataset covers a variety of chemical reactions for main group elements and can be divided into five subsets: 140 total atomization energies (TAE140), 707 heavy-atom transfer energies (HAT707), 99 bond dissociation energies (BDE99), 20 isomerization energies (ISO20), and 13 nucleophilic substitution reaction energies (SN13). Closed-shell species were computed with restricted Hartree-Fock (RHF) orbitals and open-shell species with spin-restricted open-shell Hartree-Fock (ROHF) orbitals, with the frozen-core approximation for the correlation energy calculations. HF energies were calculated with the aug-cc-pV5Z basis, and correlation energies were calculated with the aug-cc-pVTZ and aug-cc-pVQZ basis sets and extrapolated to the CBS limit. Core-valence correction values from Refs.~\citenum{Karton2011} and \citenum{Karton2017} are added to the final energies. We only considered the single-reference subset of W4-11, as determined by the $\mathrm{TAE_e[(T)]}$ diagnostic. 

\cref{fig:app_w411_rmsd} shows the root-mean-square deviation (RMSD) compared against W4-11 for each subset and the entire dataset. The correlation energy methods are grouped into three blocks: the first block, which scales as $\order(N^4)$ or $\order(N^5)$, includes second-order perturbation theory, dRPA, and dRPA+SOSEX evaluated with HF and renormalized orbital energies. We see that renormalization improves second-order perturbation theory by introducing screening-like effects, with BW-s2 using the $(2,2)$ and $(4,0)$ parameters recommended in Ref.~\citenum{Shen2026} improving upon MP2 by 2-3 kcal/mol. dRPA and dRPA+SOSEX perform much worse than second-order perturbation theory-based methods, and using renormalized orbital energies only further deteriorates the performance. For the second block of methods that scale as $\order(N^6)$, dRPA[3] with renormalized orbital energies performs much worse than CCSD, in contrast to the solid-state results. dRPA[3] with renormalized orbital energies also performs nearly 3 kcal/mol worse than HF orbital energies. Finally, we look at the performance of the third block of methods that scale as $\order(N^7)$: all of CCSD(T), CCSD(cT), CCSD(2), and CCSDnm(2) achieve chemical accuracy (RMSD of less than 1 kcal/mol) for the non-MR set of W4-11. CCSDnm(2) performs slightly better (by 0.25 kcal/mol) than CCSD(2) for this benchmark set, and even slightly surpasses CCSD(T) which is known as the ``gold standard'' of molecular quantum chemistry. Gwaltney and Head-Gordon also investigated this difference in the context of bond dissociation using CCSD(2) and CC(2)PT(2).\cite{Gwaltney2001} We thus can conclude that removing orbital renormalization effects could also be useful for developing higher-accuracy correlation energy methods for molecular quantum chemistry. 

\section{Additional supplemental figures}

\begin{figure}[H]
    \centering
    \includegraphics[width=0.5\linewidth]{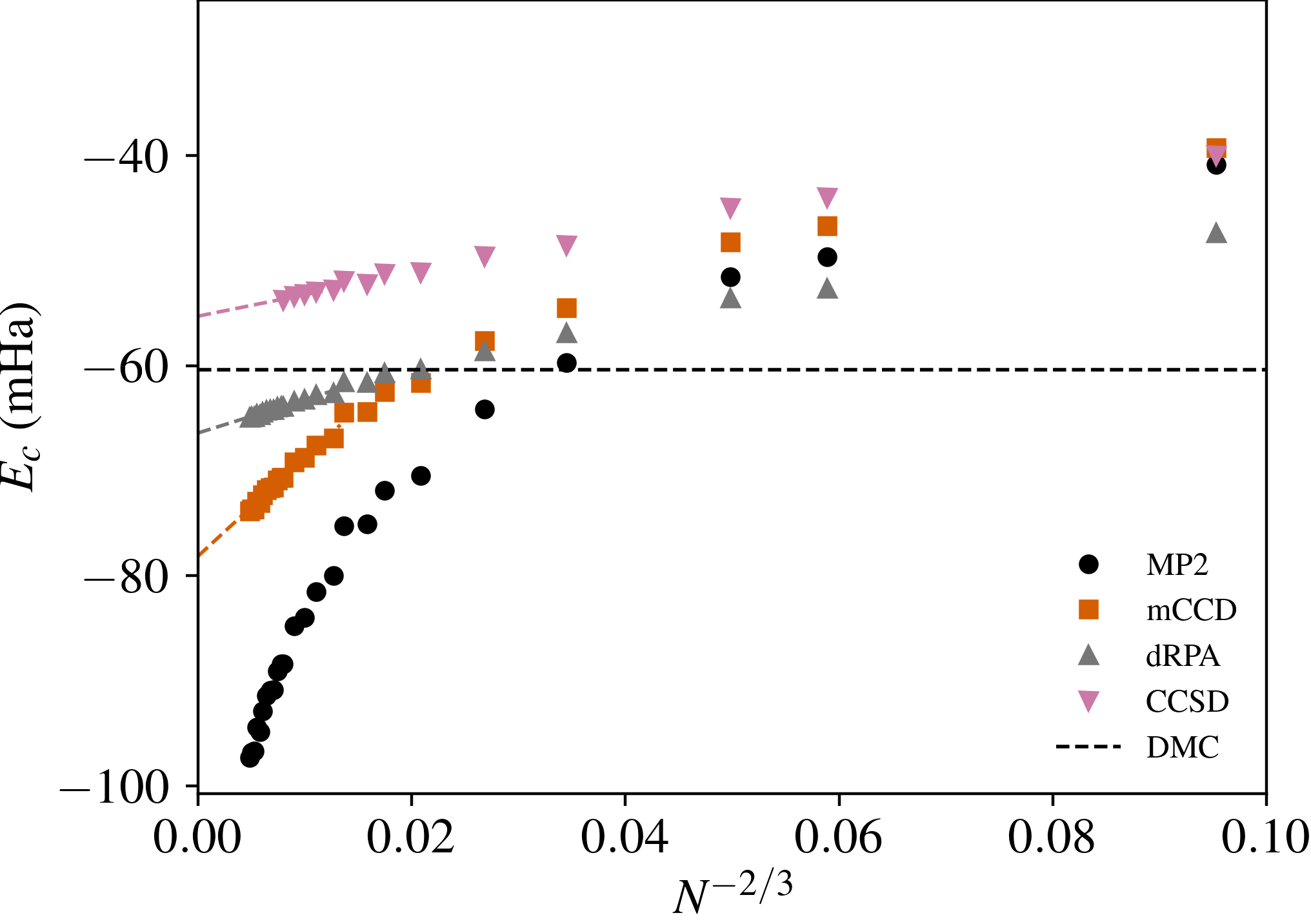}
    \caption{$E_c$ per electron of the UEG at $r_s=1$ at the CBS for MP2,
    mCCD, dRPA, and CCSD. Dashed lines show the $N^{-2/3}$ extrapolation to the TDL. The horizontal line is the DMC value from Ref.~\citenum{Azadi_CorrelationEnergyParamagnetic2023}.}
    \label{fig:app_ec_rs1}
\end{figure}

\begin{figure}[H]
    \centering
    \includegraphics[width=0.5\linewidth]{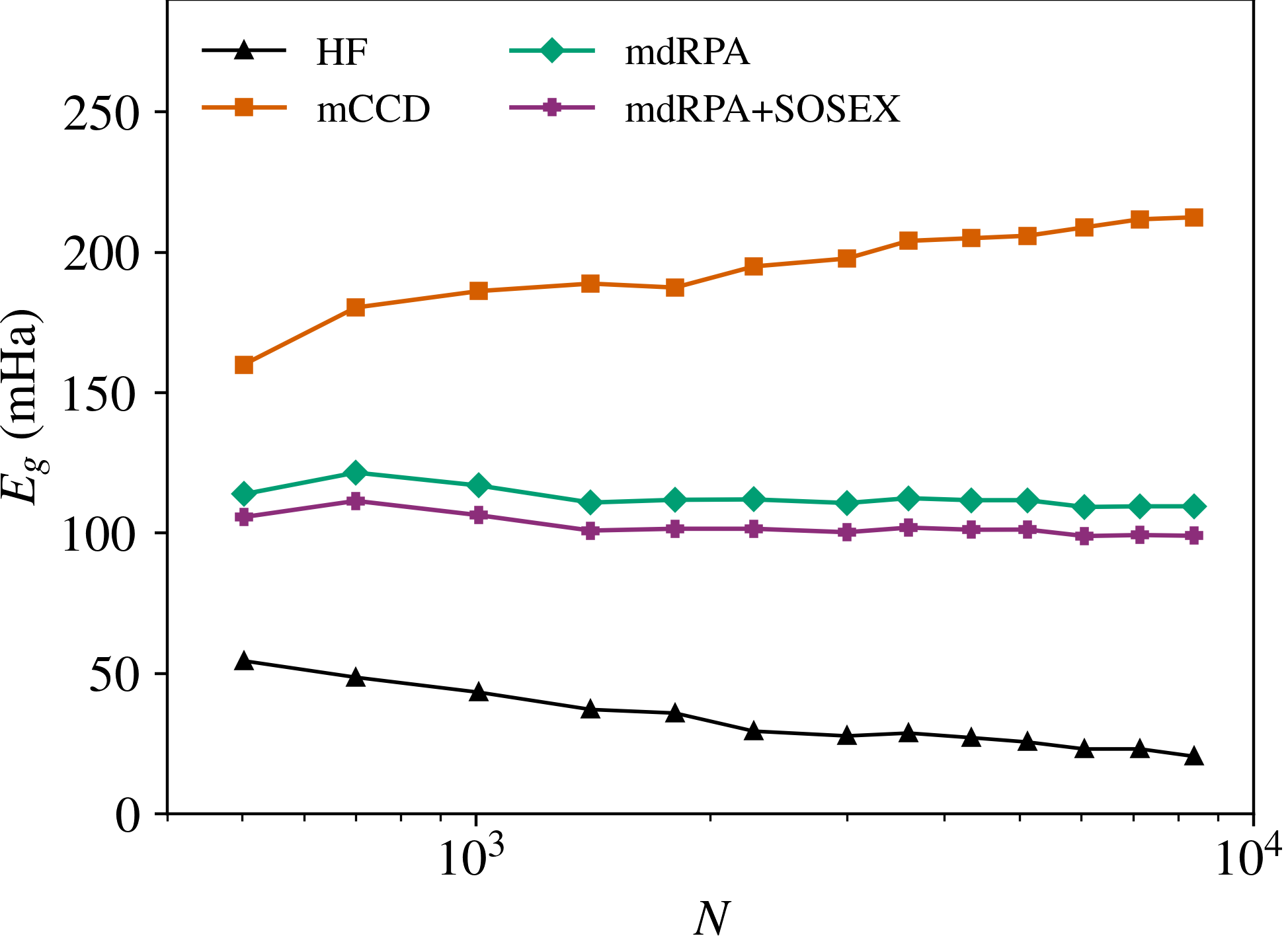}
    \caption{HOMO--LUMO gap $E_g$ of the renormalized SPEs for UEG with $N=502$--$8388$, with $\chi^2=2$, and $r_s = 4$. The undressed HF gap is shown for comparison.}
    \label{fig:app_gap}
\end{figure}

\end{document}